\documentclass[lettersize,journal]{IEEEtran}
\usepackage{amsmath,amsfonts}
\usepackage{algorithmic}
\usepackage{algorithm}
\usepackage{array}
\usepackage[caption=false,font=footnotesize,labelfont={rm,md,up},textfont={rm,md,up}]{subfig}
\usepackage{textcomp}
\usepackage{stfloats}
\usepackage{url}
\usepackage{verbatim}
\usepackage{graphicx}
\usepackage{cite}
\usepackage{amsmath,amssymb,amsthm}
\usepackage{mathtools}
\usepackage{xcolor}
\usepackage{empheq}

\newtheorem{theorem}{Theorem}
\newtheorem{lemma}{Lemma}
\newtheorem{proposition}{Proposition}
\newtheorem{corollary}{Corollary}
\newtheorem{remark}{Remark}

\begin{document}

\title{Environment Division Multiple Access (EDMA)-Enabled SWIPT Using Pinching Antennas}

\author{
	Xiang Zhang,~\IEEEmembership{Student Member,~IEEE,}
	Ke Xiong,~\IEEEmembership{Member,~IEEE,}
	Wei Chen,~\IEEEmembership{Senior Member,~IEEE,}\\
	Pingyi Fan,~\IEEEmembership{Senior Member,~IEEE,}
	Derrick Wing Kwan Ng,~\IEEEmembership{Fellow,~IEEE,}
	Khaled Ben Letaief,~\IEEEmembership{Fellow,~IEEE}
	
	\vspace{-20pt}
	
	\thanks{Xiang Zhang and Ke Xiong are with the Engineering Research Center of Network Management Technology for High Speed Railway of Ministry of Education, School of Computer Science and Technology, the Collaborative Innovation Center of Railway Traffic Safety, and the National Engineering Research Center of Advanced Network Technologies, Beijing Jiaotong University, Beijing 100044, China (e-mail: xiangzhang@bjtu.edu.cn; kxiong@bjtu.edu.cn).}
	
	\thanks{Wei Chen and Pingyi Fan are with the Department of Electronic Engineering, and also with the Beijing National Research Center for Information Science and Technology, Tsinghua University, Beijing 100084, China (e-mail: wchen@tsinghua.edu.cn; fpy@tsinghua.edu.cn).}
	
	\thanks{Derrick Wing Kwan Ng is with the School of Electrical Engineering and Telecommunications, University of New South Wales, Sydney, NSW 2052, Australia (e-mail: w.k.ng@unsw.edu.au).}
	
	\thanks{Khaled Ben Letaief is with the Department of Electrical and Computer Engineering, The Hong Kong University of Science and Technology, Hong Kong, China (e-mail: eekhaled@ece.ust.hk).}

}

\maketitle

\begin{abstract}
As a promising multiple access (MA) technique, environment division MA (EDMA) mitigates inter-user interference by strategically adjusting the positions of pinching antennas (PAs) to exploit environmental blockage in the wireless propagation environment. In this paper, we investigate an EDMA-enabled multi-user simultaneous wireless information and power transfer (SWIPT) system, where EDMA facilitates effective downlink data transmission and each user employs power splitting (PS) for information decoding (ID) and energy harvesting (EH). However, exploiting blockage entails a fundamental tradeoff between interference suppression and EH, since blocking cross-region links also reduces the available wireless power for EH. We aim to characterize the potential performance gain of EDMA over conventional time-division MA (TDMA) in SWIPT systems. To this end, we first consider a two-user scenario with minimum EH requirements and derive a semi-closed-form lower bound on the ergodic sum rate gain of EDMA over TDMA. We further establish its asymptotic tightness with respect to the exact gain in the strong-blockage regime and derive a closed-form expression for the limiting gain. We analyze the dependence of this lower bound on key system parameters. Subsequently, we consider the general multi-user scenario and formulate a sum rate maximization problem for EDMA-enabled SWIPT by jointly optimizing the PA positions and PS ratios, subject to the EH requirements. To tackle this nonconvex problem, we first derive closed-form solutions for the optimal PS ratios, thereby reformulating it as an equivalent problem involving only PA position optimization. We then develop a successive convex approximation (SCA)-based algorithm by constructing a concave quadratic approximation of the sum rate function at each iteration, where the optimal solution to the resulting convex subproblem is derived in closed form. Numerical results unveil that the presented algorithm converges rapidly to a solution that achieves a sum rate closely approaching the one obtained by exhaustive search (ES). Furthermore, EDMA significantly outperforms conventional MA schemes, including TDMA, frequency-division MA (FDMA), and non-orthogonal MA (NOMA), in the considered blockage scenarios, while its sum rate gain diminishes with more stringent EH requirements.
\end{abstract}


\section{Introduction}
\subsection{Background}
\IEEEPARstart{S}{imultaneous} wireless information and power transfer (SWIPT) enables the delivery of information and energy via the same radio-frequency (RF) signal \cite{K_Xiong_2017}. The received RF power can be converted into direct-current (DC) power via rectification \cite{Z_Wei_2022,R_Jiang_2022}. This dual functionality enables low-power Internet of Things (IoT) devices to maintain wireless connectivity while harvesting energy \cite{N_Wu_2026}, thereby extending their operating lifetimes and reducing the need for battery replacement \cite{X_Zhang_2026_1, X_Zhang_2026_2}.

In practice, a fundamental challenge in realizing the potential of SWIPT is the severe path loss during RF propagation \cite{Y_Zeng_2017}. Indeed, as the propagation distance increases, the received RF power decreases, resulting in a lower signal-to-noise ratio (SNR) at the information decoding (ID) branch and less RF power available for rectification at the energy harvesting (EH) branch \cite{X_Zhou_2013}.

Fortunately, pinching antennas (PAs) offer a promising means of mitigating path loss by flexibly reconfiguring the radiation location to shorten the propagation distance \cite{Z_Yang_2026, S_Hu_2026}. In a PA system, a dielectric waveguide guides the RF signal to an activated PA, which radiates it into free space. In fact, placing the PA in close proximity to the intended receiver can substantially reduce free-space path loss, thereby improving link quality. Moreover, the spatial reconfigurability of PAs enables line-of-sight (LoS) transmission by proactively avoiding potential blockages along the propagation path \cite{Y_Liu_2026}.

\subsection{Related Work}
Owing to their ability to dynamically reconfigure wireless propagation paths, PA-assisted wireless communication systems have been widely studied \cite{Y_Xu_2025, Z_Zhang_2025, Y_Ai_2026, Z_Wang_2025, Y_Xu_2026, V_K_Papanikolaou_2025}. By exploiting the resulting improvements in channel quality, recent studies have applied PAs to SWIPT systems. Specifically, the authors of \cite{B_Zhang_2026,R_Jiang_2026,Z_Hadzi-Velkov_2026} investigated single-user PA-assisted SWIPT systems. For multi-user PA-assisted SWIPT systems, non-orthogonal multiple access (NOMA) was investigated in \cite{Y_Li_2025,A_Agarwal_2026}, while space-division multiple access (SDMA) and rate-splitting multiple access (RSMA) were studied in \cite{H_Li_2026} and \cite{S_Bhattacharyya_2026}, respectively. Furthermore, the authors of \cite{Q_Yang_2025} showed that time-division multiple access (TDMA) could outperform both NOMA and frequency-division multiple access (FDMA) in multi-user PA-assisted SWIPT systems.

Although the spatial reconfigurability of PAs enhances wireless links and improves SWIPT performance, existing multi-user PA-assisted SWIPT designs rely on conventional multiple access (MA) schemes. Beyond enhancing individual links, flexible PA placement offers additional degrees of freedom for interference management, giving rise to a new MA paradigm termed environment division multiple access (EDMA) \cite{Z_Ding_2026, X_Zha_2026, H_Cui_2026, W_Mao_2026}. In PA-enabled EDMA, the transmitter serves multiple users concurrently over the same time-frequency resources by positioning PAs near the intended users and exploiting environmental blockage to suppress cross-region interference. EDMA has been shown to achieve a higher sum rate than TDMA in a multi-user PA system \cite{Z_Ding_2026}. Nevertheless, whether the interference-suppression benefits of EDMA can be fully exploited in SWIPT systems remains an open question.

\begin{figure}[!t]
	\centering
	\includegraphics[width=0.50\textwidth]{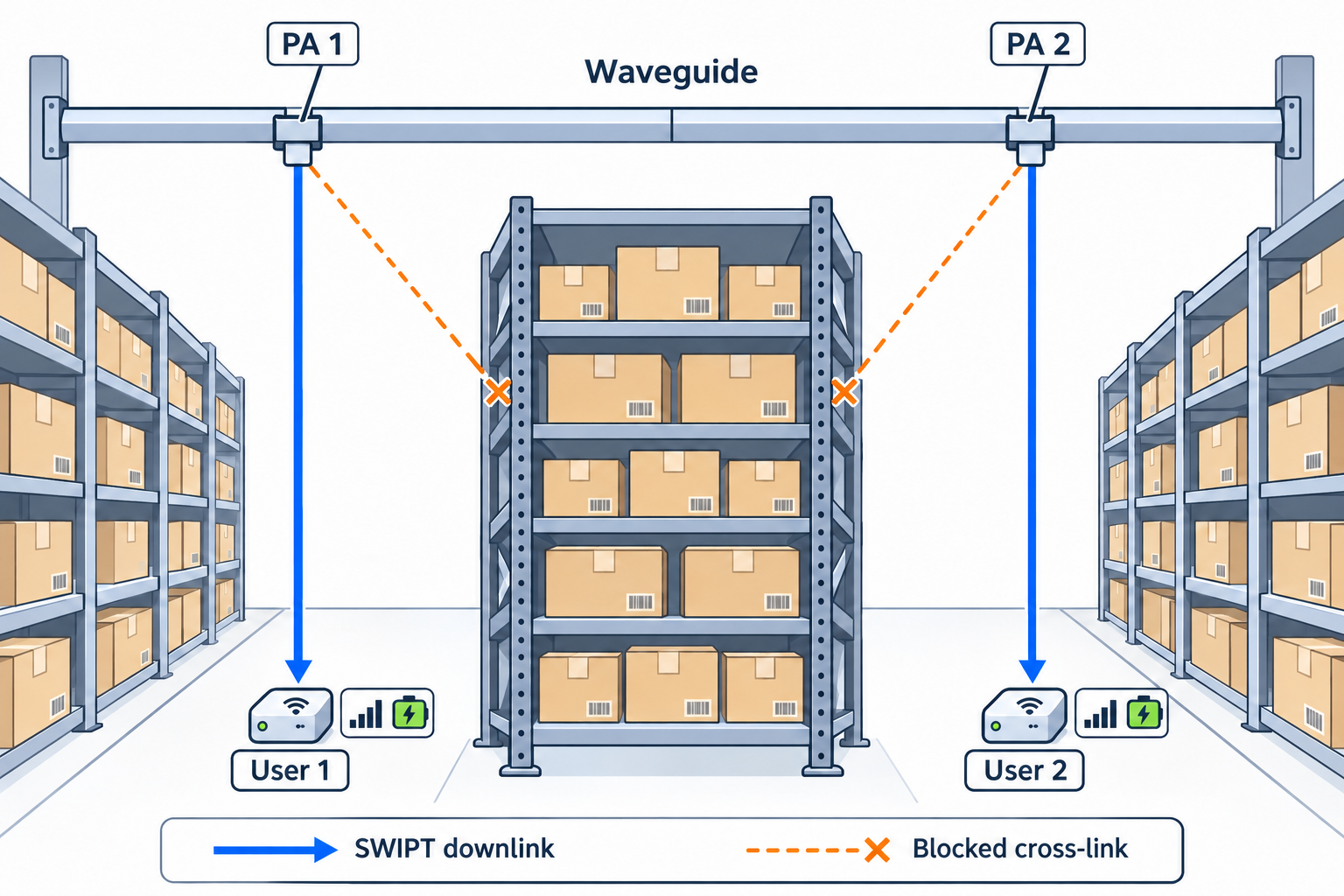}
	\caption{Application scenario of EDMA-enabled SWIPT.}
	\label{Fig1}
	\vspace{-10pt}
\end{figure}

\subsection{Motivation and Contributions}
Motivated by the spatial reuse capability of EDMA, we propose an EDMA-enabled SWIPT paradigm that proactively exploits environmental blockage to suppress cross-region interference and serve multiple users over the same time-frequency resources. This paradigm is particularly well suited to IoT-enabled warehouses, such as the one illustrated in Fig.~1, where tall shelving units provide natural propagation isolation between aisles, enabling devices in different aisles to simultaneously receive data and harvest energy over the same frequency band. To the best of our knowledge, \textit{this is the first study of EDMA-enabled SWIPT leveraging PAs.}

Unlike the aforementioned information-only communication systems, SWIPT systems can exploit cross-region signals as an additional source of RF energy for EH. Consequently, blocking these links reduces both inter-user interference during ID and the RF power available for EH, giving rise to a natural tradeoff between interference management and energy supply. This tradeoff raises two questions: 1) Under what conditions can EDMA outperform TDMA in terms of sum rate in the presence of an EH requirement? 2) How does the sum rate gain of EDMA over TDMA depend on the interplay between environmental blockage and the EH requirement? Furthermore, maximizing the EDMA sum rate subject to minimum EH requirements entails jointly optimizing PA positions and PS ratios, whose nonlinear coupling complicates both the objective function and the EH constraints. To tackle these challenges, we first derive a semi-closed-form lower bound on the ergodic sum rate gain of EDMA over TDMA in the two-user case and characterize its dependence on key system parameters. We then develop a successive convex approximation (SCA) algorithm to solve the sum rate maximization problem in the general multi-user case. The main contributions of this paper are as follows.

\begin{itemize}
	\item We propose a multi-user downlink EDMA-enabled SWIPT model based on a segmented dielectric waveguide. Each independently fed segment accommodates one active PA, and all active PAs simultaneously transmit over the same time-frequency resources. We develop a blockage-aware channel model that incorporates the probabilistic availability of cross-region LoS links. Based on this model, we derive the achievable information rates and harvested powers for both EDMA and TDMA with power splitting (PS) users. In particular, the model accounts for the dual role of cross-region signals as interference for ID and as a source of RF energy for EH, laying the foundation for characterizing the nontrivial tradeoff between interference suppression and EH. 
	
	\item We analytically characterize the sum rate gain of EDMA over TDMA in PA-assisted SWIPT systems. We first derive the optimal PS ratios for both schemes and prove that TDMA requires a PS ratio no greater than that of EDMA during ID under the same EH requirement. For the two-user case, we derive a semi-closed-form lower bound on the ergodic sum rate gain, establish its asymptotic tightness with respect to the exact gain, and obtain a closed-form expression for the limiting gain under strong blockage. We further prove that this lower bound increases monotonically with the LoS blockage parameter and establish sufficient conditions for EDMA to outperform TDMA. Finally, we identify two thresholds for the minimum EH requirement and LoS blockage that jointly determine how the gain lower bound varies with the EH requirement.
	
	\item To characterize the achievable sum rate of EDMA-enabled SWIPT in the general multi-user case, we formulate a sum rate maximization problem that jointly optimizes the PA positions and PS ratios, subject to minimum EH requirements. To tackle this nonconvex problem, we derive the optimal PS ratios in closed form, thereby reducing the original problem to PA position optimization. We then develop an SCA-based algorithm by constructing a concave quadratic approximation of the sum rate function and deriving the optimal solution to the resulting convex subproblem in closed form.
	
	\item Numerical results demonstrate that the proposed algorithm converges rapidly to a solution whose sum rate closely matches that obtained by exhaustive search (ES). Under sufficiently strong cross-region blockage, EDMA outperforms TDMA, FDMA, and NOMA in terms of sum rate, although its gain over TDMA diminishes with increasing EH requirements. Furthermore, with fixed total transmit power, the EDMA sum rate increases with the number of users over the considered range, while the TDMA sum rate remains nearly constant.
\end{itemize}

The paper proceeds as follows. Section II presents the system model. Section III analyzes the two-user ergodic sum rate gain of EDMA over TDMA. Section IV addresses multi-user sum rate maximization by developing an SCA-based algorithm. Sections V and VI present the numerical results and conclusions, respectively.

\section{System Model}
Fig.~2 illustrates the considered multi-user EDMA-enabled SWIPT system assisted by a segmented waveguide architecture, where multiple PAs activated on different segments of a dielectric waveguide simultaneously deliver information and energy to their respective users. Such simultaneous information transmission is enabled by EDMA, which exploits the spatial reconfigurability of PAs and the natural isolation provided by the propagation environment to suppress inter-user interference. Specifically, by positioning the PAs in proximity to their intended users to enhance their serving link gains and leveraging environmental blockage to suppress cross-region interference, EDMA enables multiple users to share the same time-frequency resources with limited mutual interference. Ideally, complete blockage of cross-region links enables interference-free concurrent transmissions.

\begin{figure}[!t]
	\centering
	\includegraphics[width=0.50\textwidth]{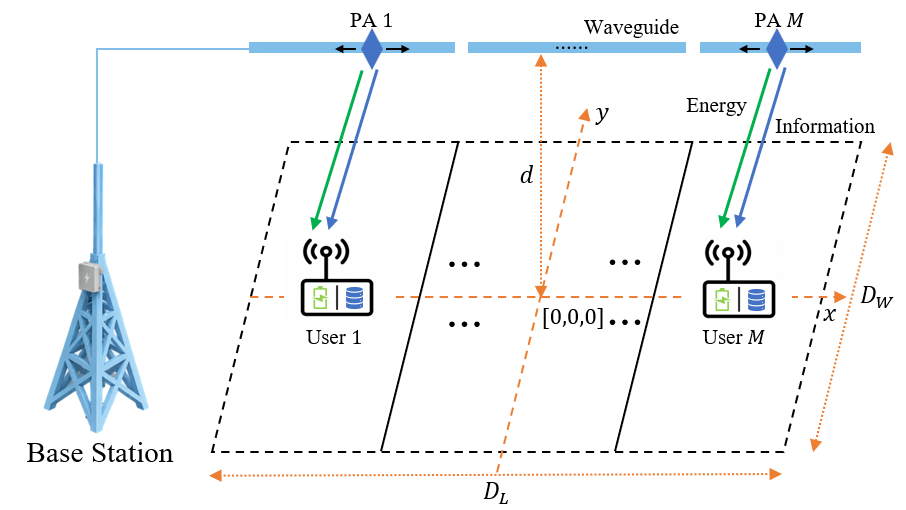}
	\caption{PA-assisted EDMA-enabled multi-user SWIPT system.}
	\label{Fig2}
	\vspace{-10pt}
\end{figure}

Following \cite{Z_Ding_2026}, the overall service area for the considered system architecture is partitioned into $M$ non-overlapping subregions $\mathcal A_m$, indexed by $m\in\mathcal M=\{1,\ldots,M\}$. The base station (BS) employs a dielectric waveguide comprising $M$ independently fed segments, each with a dedicated feed port and RF chain for independent signal generation and transmission. We assume that one single-antenna user $U_m$ is scheduled in each subregion $\mathcal A_m$ and served by a dedicated PA, denoted by $\mathrm{PA}_m$, that is activated on the corresponding waveguide segment. We refer to the link from $\mathrm{PA}_m$ to $U_m$ as the serving link and the link from $\mathrm{PA}_i$ to $U_m$, $i\neq m$, as a cross-region link. Unless otherwise specified, the users are independently and uniformly distributed within their respective subregions. Furthermore, the PA positions can be dynamically adjusted along their respective waveguide segments to enhance the serving link gains while leveraging environmental blockage to suppress cross-region interference.

\subsection{System Geometry}
The rectangular service area has dimensions $D_L\times D_W$. We establish a three-dimensional (3D) Cartesian coordinate system centered at the ground-level midpoint of the service area. The dielectric waveguide extends along the $x$-direction at an elevation of $d$. The $M$ service subregions are arranged along the $x$-axis and are assumed to have identical dimensions for analytical tractability. The left and right boundaries of subregion $\mathcal A_m$ along the $x$-axis are denoted by $x_m^{\mathrm s}$ and $x_m^{\mathrm e}$, respectively. The positions of $U_m$ and $\mathrm{PA}_i$ are given by
\begin{equation}
	\boldsymbol{\psi}_m=[x_m,y_m,0]^{\mathrm T},\quad
	\boldsymbol{\psi}_i^{\mathrm{Pin}}
	=[x_i^{\mathrm{Pin}},0,d]^{\mathrm T},
	\label{eq:positions}
\end{equation}
respectively, where $x_m\in[x_m^{\mathrm s},x_m^{\mathrm e}]$,
$y_m\in[-D_W/2,D_W/2]$, and
$x_i^{\mathrm{Pin}}\in[x_i^{\mathrm s},x_i^{\mathrm e}]$.
The Euclidean distance between $U_m$ and $\mathrm{PA}_i$ is
\begin{equation}
	\ell_{mi}
	=\left\|\boldsymbol{\psi}_m-
	\boldsymbol{\psi}_i^{\mathrm{Pin}}\right\|_2
	=\sqrt{(x_m-x_i^{\mathrm{Pin}})^2+y_m^2+d^2}.
	\label{eq:distance_general}
\end{equation}

\subsection{Channel Model}
Following \cite{C_Ouyang_2026}, we adopt a near-field spherical-wave propagation model. The complex channel coefficient from $\mathrm{PA}_i$ to $U_m$ is given by
\begin{equation}
	h_{mi}=\frac{\sqrt{\eta}}{\ell_{mi}}
	e^{-j2\pi\left(
		\frac{\ell_{mi}}{\lambda}
		+\frac{\ell_i}{\lambda_g}
		\right)},
	\label{eq:channel_model}
\end{equation}
where $\ell_i=\|\boldsymbol{\psi}_{0i}^{\mathrm{Pin}}-\boldsymbol{\psi}_i^{\mathrm{Pin}}\|_2$ denotes the propagation distance along the waveguide, and $\boldsymbol{\psi}_{0i}^{\mathrm{Pin}}$ is the feed point position of segment $i$. Here, $\lambda=c/f_c$ and $\lambda_g$ denote the free-space and guided wavelengths, respectively, with $c$ being the speed of light, $f_c$ the carrier frequency, and $\eta=c^2/(16\pi^2f_c^2)$.

The downlink baseband signal received at $U_m$ is
\begin{equation}
	r_m=\sqrt{P}\alpha_{mm}h_{mm}s_m
	+\sum\nolimits_{i\neq m}\sqrt{P}\alpha_{mi}h_{mi}s_i,
	\label{eq:received_signal}
\end{equation}
where $P$ represents the dedicated transmit power per PA, and $s_i\sim\mathcal{CN}(0,1)$ denotes the information signal transmitted by $\mathrm{PA}_i$, with $\{s_i\}_{i\in\mathcal M}$ being mutually independent. Antenna noise is assumed negligible compared with the signal processing noise introduced after PS. The binary variable $\alpha_{mi}$ indicates the LoS availability of the link from $\mathrm{PA}_i$ to $U_m$, with $\alpha_{mi}=1$ for an available link and $\alpha_{mi}=0$ for a blocked link.

In the considered EDMA system, physical obstacles between subregions can potentially block cross-region LoS links, thereby suppressing inter-user interference. However, such isolation is generally imperfect, and some interfering links may remain available. Therefore, we adopt the following probabilistic LoS blockage model \cite{Z_Ding_2026} to capture this uncertainty, i.e.,
\begin{equation}
	\Pr(\alpha_{mi}=1\mid\boldsymbol{\psi})
	=e^{-\phi\ell_{mi}^2},
	\  \forall m\neq i,
	\label{eq:LoS_probability}
\end{equation}
where $\boldsymbol{\psi}$ denotes the collection of user and PA positions, and $\phi\geq 0$ is the LoS blockage parameter that reflects the density and severity of physical obstacles. A larger $\phi$ indicates a more obstructed propagation environment and hence a higher blockage probability.

Since each PA can be positioned near its associated user, the corresponding serving link is generally less susceptible to blockage. For analytical tractability, we assume that all serving links are always available \cite{Z_Ding_2026}, i.e., $\alpha_{mm}=1$, $\forall m\in\mathcal M$. The serving link channel power gain and aggregate cross-region link channel power gain at $U_m$ are respectively given by
\begin{equation}
	S_m=|h_{mm}|^2,\quad 
	I_m=\sum\nolimits_{i\neq m}\alpha_{mi}|h_{mi}|^2.
	\label{eq:channel_gains}
\end{equation}
We assume that the BS and individual users possess perfect channel state information (CSI) for resource allocation and ID, respectively.

\subsection{EDMA-Enabled SWIPT}
Under EDMA, all $M$ PAs simultaneously transmit their respective information signals using common time-frequency resources, each with transmit power $P$~\cite{Z_Ding_2026}. Each user treats cross-region signals as interference during ID. To enable simultaneous ID and EH, $U_m$ employs PS to divide the received RF power between the EH and ID branches in proportions $\beta_m^{\rm E}\in[0,1]$ and $1-\beta_m^{\rm E}$, respectively.

The contribution of noise to EH is neglected, while the noise at the ID branch is modeled as additive white Gaussian noise with variance $\sigma^2$. The signal-to-interference-plus-noise ratio (SINR) at the ID branch of $U_m$ is
\begin{equation}
	\gamma_m^{\rm EDMA}
	=\frac{(1-\beta_m^{\rm E})PS_m}
	{(1-\beta_m^{\rm E})PI_m+\sigma^2}.
	\label{eq:EDMA_SINR}
\end{equation}
The achievable rate (in bit/s/Hz) at the ID branch and the harvested power at the EH branch of $U_m$ are given by
\begin{equation}
	R_m^{\rm EDMA}=\log_2(1+\gamma_m^{\rm EDMA}),
	\label{eq:EDMA_rate}
\end{equation}
\begin{equation}
	P_m^{\rm EDMA}=\zeta\beta_m^{\rm E}P(S_m+I_m),
	\label{eq:EH_EDMA}
\end{equation}
respectively, where $\zeta\in(0,1]$ denotes the energy conversion efficiency common to all users. Unlike the ID circuit, which treats cross-region signals as interference, the EH circuit exploits both serving and cross-region signals for energy conversion, giving rise to a nontrivial tradeoff between cross-region interference suppression and EH.

\subsection{TDMA-Enabled SWIPT}
We consider PA-assisted TDMA as a benchmark for evaluating EDMA-enabled SWIPT. Under TDMA, each transmission frame is divided into $M$ equal-duration time slots, with each user served exclusively in its assigned slot. To ensure a fair comparison in terms of average transmit power, the active PA transmits with power $MP$ during its assigned slot, whereas each PA under EDMA transmits with power $P$ throughout the frame. Thus, both schemes have the same total transmit power of $MP$ averaged over the entire transmission frame.

Let $\beta_{m,i}^{\rm T}$ denote the fraction of the RF power received by $U_m$ in slot $i$ that is allocated to EH. Since $U_m$ decodes information only in slot $m$, increasing $\beta_{m,i}^{\rm T}$ for $i\neq m$ cannot decrease the harvested power and does not affect any user's rate. Thus, an optimal choice is
\begin{equation}
    \beta_{m,i}^{\rm T}=
    \begin{cases}
        \beta_m^{\rm T}, & i=m,\\
        1, & i\neq m,
    \end{cases}
    \qquad 0\leq\beta_m^{\rm T}\leq1.
    \label{eq:slot_PS_TDMA}
\end{equation}
Averaging the harvested power over the $M$ equal slots gives
\begin{align}
	P_m^{\rm TDMA}
	&=\frac{1}{M}\sum\nolimits_{i=1}^M
	\zeta\beta_{m,i}^{\rm T}MP\alpha_{mi}|h_{mi}|^2
	\nonumber\\
	&=\zeta P(\beta_m^{\rm T}S_m+I_m).
	\label{eq:EH_TDMA}
\end{align}
Since only $\mathrm{PA}_m$ transmits in slot $m$, the frame-average achievable rate of $U_m$ is
\begin{equation}
    R_m^{\rm TDMA}=\frac{1}{M}\log_2\!\left(1+
    \frac{M(1-\beta_m^{\rm T})PS_m}{\sigma^2}\right).
    \label{eq:TDMA_rate}
\end{equation}

\section{Sum Rate Performance Analysis}
This section analyzes the sum rate performance of the EDMA-enabled SWIPT system. We first establish a lower bound on the sum rate gain of EDMA over TDMA. For the two-user case, we then account for random user locations and derive a lower bound on the ergodic sum rate gain. We further establish sufficient conditions for EDMA to outperform TDMA and examine the effects of LoS blockage and EH requirements.

\subsection{Sum Rate Gain of EDMA over TDMA}
Each user applies a PS ratio to meet a minimum frame-average harvested power $Q_m^{\min}$, which imposes the following constraints
\begin{equation}
    P_m^{\rm EDMA}\geq Q_m^{\min},\quad 
    P_m^{\rm TDMA}\geq Q_m^{\min}.
    \label{eq:EH_constraint}
\end{equation}

\begin{lemma}
\label{lemma:EH_equivalence}
Under the same system settings, EDMA and TDMA are both feasible for $U_m$ if and only if $Q_m^{\min}\leq\zeta P(S_m+I_m)$. Moreover, the optimal PS ratios satisfy $\beta_m^{\rm T,\star}\leq\beta_m^{\rm E,\star}$.
\end{lemma}

\begin{proof}
Setting both PS ratios to one in \eqref{eq:EH_EDMA} and \eqref{eq:EH_TDMA} gives the same maximum harvested power $\zeta P(S_m+I_m)$, establishing the feasibility condition. For both schemes, allocating more received power to EH during ID reduces the achievable rate. Thus, the smallest feasible PS ratios maximize the respective rates. Solving \eqref{eq:EH_constraint} gives
\begin{equation}
	\beta_m^{\rm E,\star}=\frac{Q_m^{\min}}{\zeta P(S_m+I_m)},\quad 
	\beta_m^{\rm T,\star}=\left[\frac{Q_m^{\min}-\zeta PI_m}{\zeta PS_m}\right]^+,
	\label{eq:optimal_beta}
\end{equation}
where $[x]^+=\max\{x,0\}$. If $Q_m^{\min}\leq\zeta PI_m$, then $\beta_m^{\rm T,\star}=0\leq\beta_m^{\rm E,\star}$. Otherwise, from \eqref{eq:optimal_beta}, we obtain
\begin{align}
	\beta_m^{\rm E,\star}-\beta_m^{\rm T,\star}
	&=\frac{Q_m^{\min}}{\zeta P(S_m+I_m)}
	-\frac{Q_m^{\min}-\zeta PI_m}{\zeta PS_m}
	\nonumber\\
	&=\frac{I_m[\zeta P(S_m+I_m)-Q_m^{\min}]}
	{\zeta PS_m(S_m+I_m)}
	\geq0,
\end{align}
where the inequality follows from the EH feasibility condition $Q_m^{\min}\leq\zeta P(S_m+I_m)$. This completes the proof.
\end{proof}

\begin{remark}
	First, the maximum harvested power under both EDMA and TDMA is $\zeta P(S_m+I_m)$. Any EH requirement exceeding this value is infeasible for both schemes. Second, for the same EH requirement, TDMA requires a lower or equal PS ratio during ID because each user dedicates all received RF power to EH in other users' time slots.
\end{remark}

Define the optimal ID power fractions as
\begin{equation}
	\theta_{m,\rm E}=1-\beta_m^{\rm E,\star},\quad 
	\theta_{m,\rm T}=1-\beta_m^{\rm T,\star}.
	\label{eq:theta_general}
\end{equation}
For a feasible channel realization, the instantaneous sum rate gain of EDMA over TDMA is
\begin{align}
	\Delta R_{\mathrm{sum}}
	=\sum\nolimits_{m=1}^M&\Bigg[
	\log_2\!\left(1+
	\frac{P\theta_{m,\rm E}S_m}
	{P\theta_{m,\rm E}I_m+\sigma^2}\right)
	\nonumber\\
	&-\frac{1}{M}\log_2\!\left(1+
	\frac{MP\theta_{m,\rm T}S_m}{\sigma^2}\right)
	\Bigg].
	\label{eq:original_gap}
\end{align}
When $Q_m^{\min}=0$ for all users, we have $\theta_{m,\rm E}=\theta_{m,\rm T}=1$, and \eqref{eq:original_gap} reduces to the information-only case considered in \cite{Z_Ding_2026}, which is recovered as a special case in the absence of EH requirements.

To facilitate the performance analysis in the sequel, we follow \cite{Z_Ding_2026} and retain only cross-region links from PAs on adjacent waveguide segments. A user and a PA in adjacent subregions may lie close to their shared boundary, resulting in a short propagation distance and potentially strong interference. In contrast, nonadjacent PAs are separated from the user by at least one intervening segment, making their links generally weaker and more susceptible to blockage. Moreover, considering all $M-1$ cross-region links per user results in $2^{M-1}$ possible blockage states, rendering the analytical characterization intractable. We therefore neglect the contributions of nonadjacent PAs to both interference and EH and approximate the aggregate cross-region link gain as
\begin{equation}
	I_m\approx\sum\nolimits_{i\in\mathcal N_m}
	\alpha_{mi}|h_{mi}|^2,\ 
	\mathcal N_m=\{m-1,m+1\}\cap\mathcal M.
	\label{eq:neighbor_approximation}
\end{equation}
For $M>2$, the subsequent blockage-state characterization refers to this reduced interference model. For $M=2$, \eqref{eq:neighbor_approximation} is exact since all cross-region links are retained.

For an interior user $U_m$ ($1<m<M$), the channel power gains from $\mathrm{PA}_{m-1}$ and $\mathrm{PA}_{m+1}$ are respectively given by
\begin{equation}
	g_{m,-}=|h_{m,m-1}|^2,\quad
	g_{m,+}=|h_{m,m+1}|^2.
\end{equation}
The corresponding LoS availability probabilities are
\begin{equation}
	p_{m,-}=e^{-\phi\ell_{m,m-1}^2},\quad
	p_{m,+}=e^{-\phi\ell_{m,m+1}^2}.
\end{equation}
Let $(a,b)\in\{0,1\}^2$ denote the joint blockage state of the two cross-region links, where $1$ and $0$ indicate LoS availability and blockage, respectively. Assuming that the two blockage events are conditionally independent given the user and PA positions, the corresponding joint state probabilities $\pi_m^{ab}$ are given by
\begin{subequations}
	\label{eq:four_state_prob}
	\begin{empheq}[left=\empheqlbrace]{align}
		\pi_m^{00}
		&=(1-p_{m,-})(1-p_{m,+}),
		\label{eq:opt_blockage_probability}\\
		\pi_m^{10}
		&=p_{m,-}(1-p_{m,+}),\\
		\pi_m^{01}
		&=(1-p_{m,-})p_{m,+},\\
		\pi_m^{11}
		&=p_{m,-}p_{m,+}.
	\end{empheq}
\end{subequations}
For the boundary users $U_1$ and $U_M$, each having only one adjacent PA, we set $p_{1,-}=g_{1,-}=0$ and $p_{M,+}=g_{M,+}=0$ for notational consistency.

For each blockage state $(a,b)$, the aggregate cross-region link channel power gain is
\begin{equation}
	I_m^{ab}=ag_{m,-}+bg_{m,+}.
	\label{eq:state_interference}
\end{equation}
Substituting $I_m^{ab}$ for $I_m$ in the optimal PS ratios gives the ID power fractions
\begin{align}
	\theta_{m,\rm E}^{ab}
	&=1-\frac{Q_m^{\min}}{\zeta P(S_m+I_m^{ab})},
	\label{eq:theta_ab}\\
	\theta_{m,\rm T}^{ab}
	&=1-\left[\frac{Q_m^{\min}-\zeta PI_m^{ab}}
	{\zeta PS_m}\right]^+.
	\label{eq:theta_ab_TDMA}
\end{align}
The corresponding achievable rates are
\begin{align}
	\mathcal R_{m,\rm E}^{ab}
	&=\log_2\!\left(1+
	\frac{P\theta_{m,\rm E}^{ab}S_m}
	{P\theta_{m,\rm E}^{ab}I_m^{ab}+\sigma^2}\right),
	\label{eq:state_EDMA_rate}\\
	\mathcal R_{m,\rm T}^{ab}
	&=\frac{1}{M}\log_2\!\left(1+
	\frac{MP\theta_{m,\rm T}^{ab}S_m}{\sigma^2}\right).
	\label{eq:state_TDMA_rate}
\end{align}

For given user and PA positions, averaging over the four blockage states yields the conditional rates
\begin{align}
	\overline R_{m|\boldsymbol{\psi}}^{\rm EDMA}
	&=\sum\nolimits_{a=0}^{1}\sum\nolimits_{b=0}^{1}
	\pi_m^{ab}\mathcal R_{m,\rm E}^{ab},
	\label{eq:four_state_EDMA}\\
	\overline R_{m|\boldsymbol{\psi}}^{\rm TDMA}
	&=\sum\nolimits_{a=0}^{1}\sum\nolimits_{b=0}^{1}
	\pi_m^{ab}\mathcal R_{m,\rm T}^{ab}.
	\label{eq:four_state_TDMA}
\end{align}
The resulting conditional sum rate gain of EDMA over TDMA is
\begin{equation}
	\Delta R_{\mathrm{sum}|\boldsymbol{\psi}}
	=\sum\nolimits_{m=1}^{M}
	\left(\overline R_{m|\boldsymbol{\psi}}^{\rm EDMA}
	-\overline R_{m|\boldsymbol{\psi}}^{\rm TDMA}\right).
	\label{eq:conditional_gap}
\end{equation}

\begin{lemma}
	\label{lemma:gap_lower_bound}
	The conditional sum rate gain of EDMA over TDMA satisfies
	\begin{align}
		\Delta R_{\mathrm{sum}|\boldsymbol{\psi}}
		&\geq \Delta R^{\rm LB}_{\mathrm{sum}|\boldsymbol{\psi}}
		\nonumber\\
		&=\sum\nolimits_{m=1}^{M}
		\left(
		\pi_m^{00}\mathcal R_{m,\rm E}^{00}
		-\overline R_{m|\boldsymbol{\psi}}^{\rm TDMA}
		\right).
		\label{eq:general_gap_LB}
	\end{align}
\end{lemma}

\begin{proof}
	Each term in \eqref{eq:four_state_EDMA} is nonnegative. Therefore, retaining only the state in which all neighboring cross-region links are blocked yields
	\begin{equation}
		\overline R_{m|\boldsymbol{\psi}}^{\rm EDMA}
		\geq\pi_m^{00}\mathcal R_{m,\rm E}^{00}.
		\label{eq:EDMA_rate_LB}
	\end{equation}
	Substituting \eqref{eq:EDMA_rate_LB} into \eqref{eq:conditional_gap} gives \eqref{eq:general_gap_LB}.
\end{proof}

\begin{remark}
	The lower bound on the conditional sum rate gain in \eqref{eq:general_gap_LB} retains only the interference-free state for EDMA and all blockage states for TDMA. A positive lower bound guarantees that EDMA achieves a higher conditional sum rate than TDMA.
\end{remark}

\subsection{Ergodic Sum Rate Gain Analysis for the Two-User Case}
This subsection focuses on the two-user case, i.e., $M=2$, where each user has only one adjacent PA and the approximation in \eqref{eq:neighbor_approximation} becomes exact. Both users have the same minimum EH requirement, i.e., $Q_1^{\min}=Q_2^{\min}=Q^{\min}$. We analyze the ergodic sum rate gain of EDMA over TDMA, which is obtained by averaging the conditional sum rate gain over random user locations.

To facilitate the rate gain analysis, we adopt the PA placement rule in \cite{Z_Ding_2026}, i.e., $x_m^{\mathrm{Pin}}=x_m$, $m=1,2$. Aligning each PA with its associated user along the $x$-axis minimizes the serving link distance and maximizes the corresponding channel power gain. In the next section, the achievable sum rate is maximized by optimizing the PA positions.

For given user locations, let $z=x_2-x_1\geq0$ denote the longitudinal separation between the two users. The squared serving-link and cross-region link distances are respectively given by
\begin{equation}
	u_m=y_m^2+d^2,\quad
	v_m=z^2+u_m.
	\label{eq:uv_definition}
\end{equation}
The corresponding serving link and cross-region link channel power gains are given by
\begin{equation}
	S_m=\frac{\eta}{u_m},\quad
	g_m=\frac{\eta}{v_m},
	\label{eq:two_user_gains}
\end{equation}
respectively. The cross-region LoS availability probability is
\begin{equation}
	p_m=e^{-\phi v_m}.
	\label{eq:two_user_p}
\end{equation}

\subsubsection{Ergodic Sum Rate Gain and Its Lower Bound}
We first evaluate the rate gain in each blockage state and then average over random user locations.

Let $X_m$ and $Y_m$ denote the random longitudinal and lateral coordinates of $U_m$, with realizations $x_m$ and $y_m$, respectively.  Accordingly, their longitudinal
coordinates satisfy
\begin{equation}
	X_1\sim\mathcal U[-D_L/2,0],\ 
	X_2\sim\mathcal U[0,D_L/2],
	\label{eq:X_distributions}
\end{equation}
and their lateral coordinates satisfy
\begin{equation}
	Y_1,Y_2\overset{\mathrm{i.i.d.}}{\sim}
	\mathcal U[-D_W/2,D_W/2].
	\label{eq:Y_distributions}
\end{equation}

Let $Z=X_2-X_1$ denote the random longitudinal separation between the two users. Its probability density function is
\begin{equation}
	f_Z(z)=
	\begin{cases}
		\dfrac{4z}{D_L^2}, & 0\leq z\leq D_L/2,\\[5pt]
		\dfrac{4(D_L-z)}{D_L^2}, & D_L/2<z\leq D_L,\\[5pt]
		0, & \text{otherwise}.
	\end{cases}
	\label{eq:Z_pdf}
\end{equation}
Since each PA is aligned with its associated user along the waveguide, the squared serving link and cross-region link distances for a user with lateral coordinate $y$ and longitudinal separation $z$ are, respectively,
\begin{equation}
	u(y)=y^2+d^2,
	\ 
	v(z,y)=z^2+u(y).
	\label{eq:ergodic_uv}
\end{equation}

When the cross-region link is blocked, the effective SNR at the EDMA ID branch is
\begin{equation}
	A(y)=\frac{1}{\sigma^2}\left(\frac{P\eta}{u(y)}-\frac{Q^{\min}}{\zeta}\right).
	\label{eq:A_y}
\end{equation}
The corresponding rate gain of EDMA over TDMA is
\begin{equation}
	D(y)=\log_2(1+A(y))-\frac{1}{2}\log_2(1+2A(y)).
	\label{eq:D_y}
\end{equation}

When the cross-region link is available, the TDMA user harvests energy from the other PA during the other user's time slot. Defining
\begin{equation}
	H(z,y)=\frac{1}{\sigma^2}\left(\frac{P\eta}{u(y)}-\left[\frac{Q^{\min}}{\zeta}-\frac{P\eta}{v(z,y)}\right]^+\right),
	\label{eq:H_zy}
\end{equation}
the corresponding TDMA rate in this state is
\begin{equation}
	T(z,y)=\frac{1}{2}\log_2(1+2H(z,y)).
	\label{eq:T_zy}
\end{equation}

According to Lemma~\ref{lemma:gap_lower_bound}, the two blockage states contribute $D(y)$ and $-T(z,y)$ to the gain lower bound, with probabilities $1-e^{-\phi v(z,y)}$ and $e^{-\phi v(z,y)}$, respectively. By symmetry, the two users contribute equally in expectation. Since $Z$ is independent of each user's lateral coordinate and the integrand is even in $y$, the ergodic sum rate gain satisfies
\begin{align}
	\overline{\Delta R}_{\mathrm{sum}}
	&\geq\overline{\Delta R}_{\mathrm{sum}}^{\rm LB}
	\nonumber\\
	&=\frac{4}{D_W}
	\int_0^{D_W/2}\int_0^{D_L}
	f_Z(z)\Big[
	\big(1-e^{-\phi v(z,y)}\big)D(y)
	\nonumber\\
	&\qquad\qquad
	-e^{-\phi v(z,y)}T(z,y)\Big]
	\,\mathrm dz\,\mathrm dy.
	\label{eq:ergodic_LB_simplified}
\end{align}
As shown in Fig.~3, the lower bound on the ergodic sum rate of EDMA becomes increasingly tight as the cross-region blockage becomes more pronounced. Motivated by this observation and the analytical tractability of \eqref{eq:ergodic_LB_simplified}, we focus on this lower bound in the following two-user analysis.

\begin{figure}[!t]
	\centering
	\includegraphics[width=0.5\textwidth]{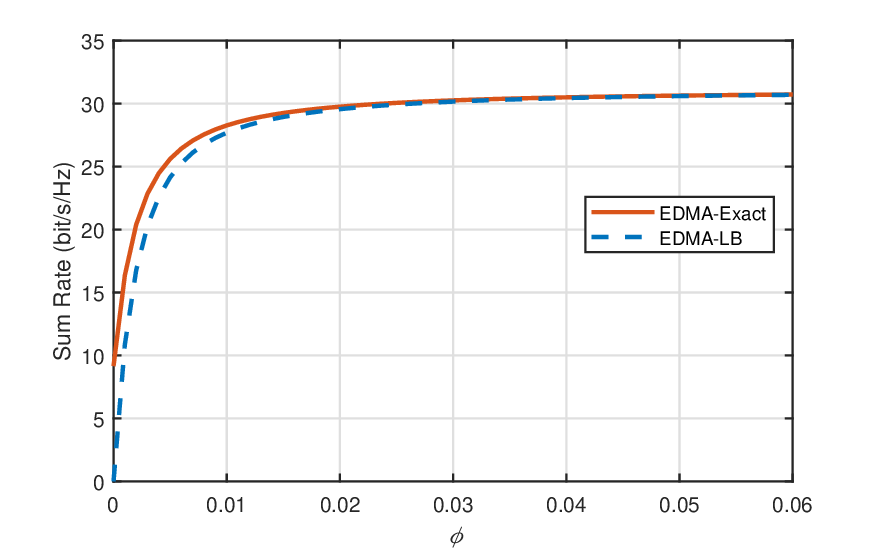}
	\caption{Comparison of the exact ergodic sum rate of EDMA and its derived lower bound versus the LoS blockage
		parameter for the two-user case.}
	\label{Fig3}
	\vspace{-10pt}
\end{figure}

\begin{theorem}
	\label{thm:ergodic_positive}
	The lower bound on the ergodic sum rate gain of EDMA over TDMA is positive if and only if
	\begin{align}
		&\mathbb E_{Z,Y}\!\left[
		\big(1-e^{-\phi v(Z,Y)}\big)D(Y)
		\right]
		\nonumber\\
		&\qquad>
		\mathbb E_{Z,Y}\!\left[
		e^{-\phi v(Z,Y)}T(Z,Y)
		\right].
		\label{eq:ergodic_positive_condition}
	\end{align}
\end{theorem}

\begin{proof}
	Rewriting \eqref{eq:ergodic_LB_simplified}
	in expectation form yields
	\begin{align}
		\overline{\Delta R}_{\mathrm{sum}}^{\rm LB}
		&=2\mathbb E_{Z,Y}\!\left[
		\big(1-e^{-\phi v(Z,Y)}\big)D(Y)
		\right]
		\nonumber\\
		&\quad-2\mathbb E_{Z,Y}\!\left[
		e^{-\phi v(Z,Y)}T(Z,Y)
		\right].
	\end{align}
	The desired result follows immediately.
\end{proof}

\begin{remark}
	Theorem~\ref{thm:ergodic_positive} reveals a tradeoff between the spatial reuse benefit of EDMA and the additional EH benefit of TDMA. The left-hand side of \eqref{eq:ergodic_positive_condition} represents the expected spatial reuse gain under cross-region blockage, while the right-hand side represents the expected TDMA rate contribution when cross-region links are available for additional EH.
\end{remark}

For the subsequent analysis, define
\begin{equation}
	D_{\min}=D(D_W/2),
	\quad
	D_{\max}=D(0).
	\label{eq:D_extrema}
\end{equation}
Under the strict EH feasibility condition $Q^{\min}<\zeta P\eta/(d^2+D_W^2/4)$, we have $A(y)>0$. Since $D(y)$ increases
with $A(y)$, we obtain
\begin{equation}
	0<D_{\min}
	\leq D(y)\leq D_{\max}.
	\label{eq:D_bounds}
\end{equation}
Since $H(z,y)\leq P\eta/(\sigma^2u(y))$ and $u(y)\geq d^2$,
\begin{equation}
    T(z,y) \leq T_{\max} = \frac12\log_2\left(1+\frac{2P\eta}{\sigma^2d^2}\right).
    \label{eq:T_bound}
\end{equation}

\subsubsection{Impact of LoS Blockage}
We first investigate how the LoS blockage parameter $\phi$ affects the lower bound on the ergodic sum rate gain.

\begin{proposition}
	\label{prop:ergodic_gain_vs_phi}
	The lower bound on the ergodic sum rate gain is strictly increasing in the LoS blockage parameter $\phi$. Furthermore, there exists a unique threshold $\phi^\star>0$ such that
	\begin{equation}
		\overline{\Delta R}_{\mathrm{sum}}^{\rm LB}>0
		\iff \phi>\phi^\star.
		\label{eq:ergodic_phi_threshold}
	\end{equation}
	Since $\phi^\star$ generally does not admit a tractable closed-form expression, a sufficient condition for a positive ergodic sum rate gain is
	\begin{equation}
		\phi>
		\frac{1}{d^2}
		\ln\left(
		1+\frac{T_{\max}}{D_{\min}}
		\right).
		\label{eq:ergodic_phi_sufficient}
	\end{equation}
\end{proposition}
The proof is given in Appendix~\ref{app:proof_phi}.

\begin{remark}
	Proposition~\ref{prop:ergodic_gain_vs_phi} shows that cross-region blockage suppresses inter-user interference, thereby enabling EDMA to outperform TDMA when $\phi$ exceeds a certain threshold.
\end{remark}

Proposition~\ref{prop:ergodic_gain_vs_phi} establishes that gain lower bound increases with $\phi$. Next, we characterize the limiting gain as $\phi\to\infty$.
\begin{corollary}
	\label{cor:strong_blockage_gain}
	The lower bound on the ergodic sum rate gain is asymptotically tight in the strong-blockage regime. Specifically, as $ \phi\rightarrow\infty $, both the exact gain and its lower bound converge to the following closed-form expression:
	\begin{equation}
		\lim_{\phi\to\infty}\overline{\Delta R}_{\mathrm{sum}} 
		=2D_{\min}+\frac{2}{\ln 2}
		\big[2F(s_1)-F(s_2)-F(s_0)\big],
		\label{eq:strong_blockage_closed_form}
	\end{equation}
	where, for $k=0,1,2$,
	\begin{equation}
		s_k=\frac{(D_W/2)^2(\sigma^2-kQ^{\min}/\zeta)}
		{d^2(\sigma^2-kQ^{\min}/\zeta)+kP\eta},
	\end{equation}
	and
	\begin{equation}
		F(s)=
		\begin{cases}
			\dfrac{\arctan\sqrt{s}}{\sqrt{s}}, & s>0,\\[5pt]
			1, & s=0,\\[3pt]
			\dfrac{\operatorname{artanh}\sqrt{-s}}{\sqrt{-s}}, & -1<s<0.
		\end{cases}
	\end{equation}
\end{corollary}
The proof is given in Appendix~\ref{app:proof_strong_blockage}.

\begin{remark}
	Corollary~\ref{cor:strong_blockage_gain} characterizes the maximum spatial reuse benefit of EDMA under complete cross-region blockage. 
\end{remark}

\subsubsection{Impact of Minimum EH Requirements}
Finally, we investigate how the minimum EH requirement $Q^{\min}$ affects the lower bound on the ergodic sum rate gain. Unlike the effect of $\phi$, the effect of $Q^{\min}$ is less straightforward. We therefore analyze the sensitivity of the lower bound to $Q^{\min}$ and characterize its dependence on $\phi$.

\begin{proposition}
	\label{prop:ergodic_gain_vs_Qmin}
	Define
	\begin{align}
		a_{Q^{\min}}(y)&=\frac{A(y)}{[1+A(y)][1+2A(y)]},\label{eq:EH_aQ}\\
		b_{Q^{\min}}(z,y)&=\frac{\mathbf{1}\{Q^{\min}>\zeta P\eta/v(z,y)\}}{1+2H(z,y)},\label{eq:EH_bQ}
	\end{align}
	where $\mathbf{1}\{\cdot\}$ denotes the indicator function. The derivative of the lower bound on the ergodic sum rate gain with respect to $Q^{\min}$ is
	\begin{align}
		\frac{\partial\overline{\Delta R}_{\mathrm{sum}}^{\rm LB}}{\partial Q^{\min}}
		&=\frac{2}{\zeta\sigma^2\ln 2}\mathbb E_{Z,Y}\Big[
		e^{-\phi v(Z,Y)}b_{Q^{\min}}(Z,Y)\nonumber\\
		&\quad-(1-e^{-\phi v(Z,Y)})a_{Q^{\min}}(Y)\Big].
		\label{eq:ergodic_Q_derivative}
	\end{align}
	At $Q^{\min}=0$, the derivative is interpreted as a right-hand derivative. For each fixed and feasible $Q^{\min}$, this derivative is strictly decreasing with $\phi$. Define
	\begin{equation}
		Q_0=\frac{\zeta P\eta}{D_L^2+D_W^2/4+d^2}.
		\label{eq:EH_cross_threshold}
	\end{equation}
	For $0\leq Q^{\min}\leq Q_0$, the derivative is zero at $\phi=0$ and strictly negative for all $\phi>0$. For $Q^{\min}>Q_0$, there exists a unique threshold $\phi_{\mathrm{EH}}^\star(Q^{\min})>0$ such that
	\begin{equation}
		\frac{\partial
			\overline{\Delta R}_{\mathrm{sum}}^{\rm LB}}
		{\partial Q^{\min}}
		\begin{cases}
			>0, & \phi<\phi_{\mathrm{EH}}^\star(Q^{\min}),\\
			=0, & \phi=\phi_{\mathrm{EH}}^\star(Q^{\min}),\\
			<0, & \phi>\phi_{\mathrm{EH}}^\star(Q^{\min}).
		\end{cases}
		\label{eq:EH_sensitivity_threshold}
	\end{equation}
	The threshold $\phi_{\mathrm{EH}}^\star(Q^{\min})$
	is the unique positive solution of
	\begin{align}
		&\int_0^{\frac{D_W}{2}}\!\!\!\!\int_0^{D_L}\!\!\!\!\!
		f_Z(z)
		e^{-\phi_{\mathrm{EH}}^\star(Q^{\min})v(z,y)}\!
		\bigl[a_{Q^{\min}}\!(y)\!+\!b_{Q^{\min}}\!(z,y)\bigr]\!\!
		\,\mathrm dz\!\,\mathrm dy
		\nonumber\\
		&=
		\int_0^{\frac{D_W}{2}}a_{Q^{\min}}(y)\,\mathrm dy.
		\label{eq:EH_threshold_integral}
	\end{align}
\end{proposition}
The proof is given in Appendix~\ref{app:proof_Qmin}.

\begin{remark}
	Proposition~\ref{prop:ergodic_gain_vs_Qmin} reveals that the impact of the minimum EH requirement on the gain lower bound depends on both the EH requirement and environmental blockage. When $ Q^{\min}\leq Q_0 $, increasing $ Q^{\min} $ leaves the lower bound unchanged at $ \phi=0 $ but reduces it for any $ \phi>0 $. When $ Q^{\min}>Q_0 $, increasing $ Q^{\min} $ improves the lower bound under weak blockage ($ \phi<\phi_{\mathrm{EH}}^\star $), has no first-order effect at the critical threshold ($ \phi=\phi_{\mathrm{EH}}^\star $), and reduces it under strong blockage ($ \phi>\phi_{\mathrm{EH}}^\star $).
\end{remark}

\vspace{-15pt}
\section{Sum Rate Maximization of EDMA-Enabled SWIPT}
In the previous section, we set $x_m^{\mathrm{Pin}}=x_m$ for analytical tractability. Since PA positions affect both serving link gains and cross-region blockage probabilities, we now investigate how jointly adjusting PA positions and PS ratios can maximize the downlink sum rate of multi-user EDMA-enabled SWIPT systems under minimum EH constraints.

\vspace{-15pt}
\subsection{Problem Formulation}
For given user locations, we aim to maximize the conditional sum rate of EDMA by jointly optimizing the PA positions and PS ratios subject to minimum EH requirements. Let $\mathbf{x}^{\mathrm{Pin}}=[x_1^{\mathrm{Pin}},\ldots, x_M^{\mathrm{Pin}}]^{\mathrm T}\in\mathbb R^{M\times 1}$ denote the PA position vector and $\beta_m^{ab}$ denote the PS ratio of $U_m$ in blockage state $(a,b)$. The problem is formulated as

\begin{subequations}
	\begin{align}
		\mathrm{(P1)}:\ 
		&\max_{\mathbf{x}^{\mathrm{Pin}},\{\beta_m^{ab}\}}\ 
		\sum\nolimits_{m=1}^{M}
		\sum\nolimits_{a=0}^{1}
		\sum\nolimits_{b=0}^{1}
		\pi_m^{ab}
		\nonumber\\[-2pt]
		&\quad\times\log_2\!\left(
		1+\frac{(1-\beta_m^{ab})PS_m}
		{(1-\beta_m^{ab})PI_m^{ab}+\sigma^2}
		\right)
		\label{prob:P1a}\\
		\mathrm{s.t.}\ 
		&\zeta\beta_m^{ab}P(S_m+I_m^{ab})
		\geq Q^{\min},\ \forall m,a,b,
		\label{prob:P1b}\\
		&0\leq\beta_m^{ab}\leq1,\ \forall m,a,b,
		\label{prob:P1c}\\
		&x_m^{\mathrm s}\leq x_m^{\mathrm{Pin}}
		\leq x_m^{\mathrm e},\ \forall m.
		\label{prob:P1d}
	\end{align}
\end{subequations}
Here, $\pi_m^{ab}$ and $I_m^{ab}$ are given by \eqref{eq:four_state_prob} and \eqref{eq:state_interference}, respectively. Constraint \eqref{prob:P1b} imposes a common minimum EH requirement $Q^{\min}$ on all users in every blockage state. Constraints \eqref{prob:P1c} and \eqref{prob:P1d} specify the feasible ranges of the PS ratios and PA positions, respectively.

\subsection{Optimal PS Ratios and Problem Reformulation}
For any given feasible PA positions, substituting $I_m^{ab}$ for $I_m$ in \eqref{eq:optimal_beta} yields the optimal PS ratio of $U_m$ in blockage state $(a,b)$, i.e.,
\begin{equation}
	\beta_m^{ab,\star}
	=\frac{Q^{\min}}{\zeta P(S_m+I_m^{ab})}.
	\label{eq:optimal_PS_optimization}
\end{equation}
For $Q^{\min}>0$, an available cross-region link reduces the PS ratio required for EH but introduces interference during ID.

Since state $(0,0)$ yields the minimum received RF power at $U_m$, satisfying the EH requirement in this state guarantees feasibility in all other states. Therefore, constraints \eqref{prob:P1b} and \eqref{prob:P1c} are jointly feasible for all blockage states if and only if
\begin{equation}
	Q^{\min}\ell_{mm}^2\leq\zeta P\eta,
	\quad\forall m.
	\label{eq:state_feas}
\end{equation}

Since $\ell_{mm}^2=(x_m^{\mathrm{Pin}}-x_m)^2+y_m^2+d^2$, for $Q^{\min}>0$, we define
\begin{equation}
	\delta_m=\sqrt{\frac{\zeta P\eta}{Q^{\min}}-y_m^2-d^2}.
\end{equation}
A negative radicand makes (P1) infeasible. Otherwise, combining \eqref{eq:state_feas} with \eqref{prob:P1d} gives the feasible interval of $\mathrm{PA}_m$
\begin{equation}
	\underline{x}_m^{\mathrm{Pin}}\!=\!\max\{x_m^{\mathrm s},x_m-\delta_m\},\ 
	\overline{x}_m^{\mathrm{Pin}}\!=\!\min\{x_m^{\mathrm e},x_m+\delta_m\}.
	\label{eq:pa_intervals}
\end{equation}
For $Q^{\min}=0$, we have $\underline{x}_m^{\mathrm{Pin}}=x_m^{\mathrm s}$ and $\overline{x}_m^{\mathrm{Pin}}=x_m^{\mathrm e}$. The feasible set of PA positions is thus given by
\begin{equation}
	\mathcal X=\prod\nolimits_{m=1}^{M}
	[\underline{x}_m^{\mathrm{Pin}},
	\overline{x}_m^{\mathrm{Pin}}],
\end{equation}
which is assumed to be nonempty.

Substituting \eqref{eq:optimal_PS_optimization} into \eqref{prob:P1a} reduces (P1) to the following equivalent PA position optimization problem
\begin{equation}
	\mathrm{(P2)}:\quad
	\max_{\mathbf{x}^{\mathrm{Pin}}\in\mathcal X}\;
	F(\mathbf{x}^{\mathrm{Pin}})
	=\sum\nolimits_{m=1}^{M}
	\sum\nolimits_{a,b}
	\pi_m^{ab}\mathcal R_{m,\rm E}^{ab},
	\label{prob:P2}
\end{equation}
where $\mathcal R_{m,\rm E}^{ab}$ is given by \eqref{eq:state_EDMA_rate} with the optimal PS ratio in \eqref{eq:optimal_PS_optimization}.

\subsection{SCA-Based PA Position Optimization}
Problem (P2) is severely nonconvex because its objective involves products of blockage state probabilities and achievable rates, both of which are generally nonconcave in the PA positions. To efficiently address (P2), we develop an SCA-based algorithm that exploits the Lipschitz continuity of the objective gradient to approximate the objective function by a concave quadratic function \cite{X_Zhang_2025}.

\subsubsection{Gradient of the Conditional Sum Rate}
Let $\nabla$ denote the gradient operator with respect to $\mathbf{x}^{\mathrm{Pin}}$. By the product rule, the gradient of the objective function in \eqref{prob:P2} is
\begin{equation}
	\nabla F=\sum\nolimits_{m=1}^M\sum\nolimits_{a,b}
	\left(\mathcal R_{m,\rm E}^{ab}\nabla\pi_m^{ab}
	+\pi_m^{ab}\nabla\mathcal R_{m,\rm E}^{ab}\right).
	\label{eq:full_gradient}
\end{equation}
From \eqref{eq:optimal_PS_optimization}, we obtain
\begin{equation}
	\nabla\theta_{m,\rm E}^{ab}
	=\frac{Q^{\min}(\nabla S_m+\nabla I_m^{ab})}
	{\zeta P(S_m+I_m^{ab})^2}.
\end{equation}
Differentiating \eqref{eq:state_EDMA_rate} yields
\begin{align}
	\nabla\mathcal R_{m,\rm E}^{ab}
	&=\frac{P}{\ln 2}\Bigg[
	\frac{\nabla S_m+\nabla I_m^{ab}}
	{P(S_m+I_m^{ab})-Q^{\min}/\zeta+\sigma^2}
	\nonumber\\
	&\quad-\frac{\theta_{m,\rm E}^{ab}\nabla I_m^{ab}
		+I_m^{ab}\nabla\theta_{m,\rm E}^{ab}}
	{P\theta_{m,\rm E}^{ab}I_m^{ab}+\sigma^2}
	\Bigg].
	\label{eq:full_rate_gradient}
\end{align}
For $i\in\mathcal N_m\cup\{m\}$, the channel power gain $g_{mi}=\eta/\ell_{mi}^2$ and the cross-region link availability probability $p_{mi}=e^{-\phi\ell_{mi}^2}$ ($i\neq m$) satisfy
\begin{align}
	\frac{\partial g_{mi}}{\partial x_i^{\mathrm{Pin}}}
	&=-\frac{2\eta(x_i^{\mathrm{Pin}}-x_m)}
	{\ell_{mi}^4},
	\nonumber\\
	\frac{\partial p_{mi}}{\partial x_i^{\mathrm{Pin}}}
	&=-2\phi(x_i^{\mathrm{Pin}}-x_m)p_{mi},
	\quad i\neq m.
\end{align}
All other partial derivatives are zero. Since $S_m=g_{mm}$, $\nabla S_m$ follows directly. The gradients $\nabla I_m^{ab}$ and $\nabla\pi_m^{ab}$ are obtained by differentiating \eqref{eq:state_interference} and \eqref{eq:four_state_prob}, respectively.

\subsubsection{Convex Subproblem and Closed-Form Solution}
Since $d>0$, $\sigma^2>0$, and the EH constraints are satisfied, the denominators in \eqref{eq:full_rate_gradient} are strictly positive on $\mathcal X$. Hence, $F$ is twice continuously differentiable in a neighborhood of the compact feasible set $\mathcal X$. Its Hessian is therefore bounded on $\mathcal X$, implying that $\nabla F$ is Lipschitz continuous with Lipschitz constant $L>0$.

At iteration $k$, let $\mathbf g^{(k)}=\nabla F(\mathbf{x}^{\mathrm{Pin},(k)})$. For a given curvature parameter $\lambda_k>0$, we construct the following concave quadratic approximation:
\begin{align}
	\widehat F_k(\mathbf{x}^{\mathrm{Pin}})
	&=F(\mathbf{x}^{\mathrm{Pin},(k)})+(\mathbf g^{(k)})^{\mathrm T}
	(\mathbf{x}^{\mathrm{Pin}}-\mathbf{x}^{\mathrm{Pin},(k)})
	\nonumber\\
	&\quad-\frac{\lambda_k}{2}
	\|\mathbf{x}^{\mathrm{Pin}}-\mathbf{x}^{\mathrm{Pin},(k)}\|_2^2.
	\label{eq:full_surrogate}
\end{align}
For $\lambda_k\geq L$, \eqref{eq:full_surrogate} provides a global concave quadratic lower bound on $F$ over $\mathcal X$~\cite{W_Ma_2024}. The resulting convex subproblem is
\begin{equation}
	\mathrm{(P3)}:\quad
	\max_{\mathbf{x}^{\mathrm{Pin}}\in\mathcal X}\;
	\widehat F_k(\mathbf{x}^{\mathrm{Pin}}).
	\label{prob:P3}
\end{equation}
By construction, $\widehat F_k$ is strictly concave and matches both the value and gradient of $F$ at $\mathbf{x}^{\mathrm{Pin},(k)}$.

\begin{lemma}
	\label{lemma:closed_PA_update}
	For any $\lambda_k>0$, the unique optimal solution $\mathbf{x}^{\mathrm{Pin},(k+1)}$ to (P3) is given by
	\begin{equation}
		x_m^{\mathrm{Pin},(k+1)}
		=\min\!\left\{\overline{x}_m^{\mathrm{Pin}},
		\max\!\left\{\underline{x}_m^{\mathrm{Pin}},
		x_m^{\mathrm{Pin},(k)}
		+\frac{g_m^{(k)}}{\lambda_k}\right\}\right\},
		\label{eq:closed_PA_update}
	\end{equation}
	where $g_m^{(k)}$ is the $m$-th element of $\mathbf g^{(k)}$.
\end{lemma}

\begin{proof}
	Completing the square in \eqref{eq:full_surrogate} transforms (P3) into
	\begin{equation}
		\min_{\mathbf{x}^{\mathrm{Pin}}\in\mathcal X}
		\left\|\mathbf{x}^{\mathrm{Pin}}
		-\left(\mathbf{x}^{\mathrm{Pin},(k)}
		+\frac{\mathbf g^{(k)}}{\lambda_k}\right)\right\|_2^2.
	\end{equation}
	Since $\mathcal X$ is a Cartesian product of intervals, the minimization separates into $M$ scalar problems. Each strictly convex quadratic is minimized by projecting its unconstrained minimizer onto the corresponding interval, yielding \eqref{eq:closed_PA_update}.
\end{proof}

Although each update depends on the rates of adjacent users through $g_m^{(k)}$, all PA positions can be updated in parallel.

To ensure that $\widehat F_k$ is a global lower bound on $F$, the parameter $\lambda_k$ should satisfy $\lambda_k\geq L$. However, determining the Lipschitz constant $L$ explicitly is challenging due to the complicated structure of the objective function. Therefore, we employ a backtracking line search to determine a suitable $\lambda_k$ without explicitly computing $L$. Specifically, at each iteration, we initialize $\lambda_k=\mu>0$ and compute the PA positions using \eqref{eq:closed_PA_update}. We then check whether
\begin{equation}
	F(\mathbf{x}^{\mathrm{Pin},(k+1)})\geq\widehat F_k(\mathbf{x}^{\mathrm{Pin},(k+1)}).
	\label{eq:accept_PA}
\end{equation}
If \eqref{eq:accept_PA} is not satisfied, we update $\lambda_k\leftarrow\tau\lambda_k$, where $\tau>1$, and recompute the PA positions until \eqref{eq:accept_PA} holds. The proposed SCA-based algorithm is summarized in Algorithm~\ref{alg:full_sca}.

\begin{algorithm}[!t]
\caption{SCA-Based PA Position Optimization}
\label{alg:full_sca}
\begin{algorithmic}[1]
\REQUIRE Feasible intervals, $\mu>0$, $\tau>1$, $\epsilon>0$, $K_{\max}$.
\STATE Set $x_m^{\mathrm{Pin},(0)}=x_m$ for all $m$.
\FOR{$k=0,\ldots,K_{\max}-1$}
    \STATE Compute $\mathbf g^{(k)}$ from \eqref{eq:full_gradient} and set $\lambda_k=\mu$.
    \STATE Compute $\mathbf{x}^{\mathrm{Pin},(k+1)}$ using \eqref{eq:closed_PA_update}.
    \WHILE{\eqref{eq:accept_PA} is violated}
        \STATE Set $\lambda_k\gets\tau\lambda_k$ and recompute $\mathbf{x}^{\mathrm{Pin},(k+1)}$.
    \ENDWHILE
    \IF{$\lambda_k\|\mathbf{x}^{\mathrm{Pin},(k+1)}-\mathbf{x}^{\mathrm{Pin},(k)}\|_2\leq\epsilon$}
        \STATE Stop the iteration.
    \ENDIF
\ENDFOR
\ENSURE Final PA positions and per-state PS ratios from \eqref{eq:optimal_PS_optimization}.
\end{algorithmic}
\end{algorithm}

\vspace{-10pt}
\subsection{Convergence and Computational Complexity}
\subsubsection{Convergence Analysis}
The optimality of (P3) and \eqref{eq:accept_PA} ensure that the objective sequence is nondecreasing. Since $F$ is continuous over the compact feasible set $\mathcal X$, the objective sequence is bounded above and thus converges. Furthermore, the strong concavity of the quadratic approximations in \eqref{eq:full_surrogate} and the boundedness of $\lambda_k$ imply that $\lambda_k\|\mathbf{x}^{\mathrm{Pin},(k+1)}-\mathbf{x}^{\mathrm{Pin},(k)}\|_2\to 0$. Taking limits along any convergent subsequence in the first-order optimality condition of (P3) shows that every accumulation point is a stationary point of (P2).

\subsubsection{Computational Complexity}
The proposed algorithm performs $K$ SCA iterations, each involving at most $B$ backtracking trials. By Lemma~\ref{lemma:closed_PA_update}, updating each PA position requires only $\mathcal O(1)$ operations. Hence, updating all $M$ PA positions and evaluating the objective function require $\mathcal O(M)$ operations per trial, resulting in an overall complexity of $\mathcal O(KBM)$.

\vspace{-10pt}
\section{Numerical Simulation}
This section evaluates the sum rate performance of the EDMA-enabled SWIPT system. We first evaluate the lower bound on the ergodic sum rate gain of EDMA over TDMA in the two-user case and then present the results of conditional sum rate maximization for the general multi-user case.

Table~\ref{tab:simulation_parameters} lists the default simulation parameters. For the two-user case, we numerically evaluate the gain lower bound in \eqref{eq:ergodic_LB_simplified} by integrating over the user locations. For the general multi-user case, we evaluate all schemes using the same 100 independent user deployments and report the average conditional sum rate. If the minimum EH requirements cannot be simultaneously satisfied for all users in a given deployment, the corresponding sum rate is set to zero. We refer to the presented SCA-based algorithm for sum rate maximization of the EDMA-enabled SWIPT system as EDMA-PA-SCA. We evaluate its performance against the following benchmarks.

\begin{table}[t]
	\centering
	\caption{Default Simulation Parameters}
	\label{tab:simulation_parameters}
	\begin{tabular}{lcc}
		\hline
		Parameter & Notation & Value \\
		\hline
		Number of users and PAs & $M$ & $2-10$ \\
		Service-area length & $D_L$ & $40$ m \\
		Service-area width & $D_W$ & $10$ m \\
		Waveguide height & $d$ & $3$ m \\
		Carrier frequency & $f_c$ & $28$ GHz \\
		Transmit power per PA under EDMA & $P$ & $10-40$ dBm \\
		Noise power & $\sigma^2$ & $-90$ dBm \\
		LoS blockage parameter & $\phi$ & $0-0.06$ \\
		Energy conversion efficiency & $\zeta$ & $0.5$ \\
		Minimum harvested power & $Q^{\min}$ & $0.107$ nW \\
		\hline
	\end{tabular}
\vspace{-15pt}
\end{table}

\subsubsection{Exhaustive-Search EDMA (EDMA-PA-ES)}
EDMA-PA-ES discretizes each waveguide segment with a grid spacing of $0.001$~m and exhaustively searches for the feasible PA position combination maximizing the sum rate, yielding the globally optimal solution on the discretized grid.

\subsubsection{Fixed-Position EDMA (EDMA-PA-FP)}
EDMA-PA-FP fixes each PA at its associated user's longitudinal coordinate ($x_m^{\mathrm{Pin}}=x_m$). This benchmark evaluates the gain from jointly adjusting the PA positions to exploit cross-region blockage. 

\subsubsection{PA-assisted TDMA (TDMA-PA)}
Each frame is divided into $M$ equal-duration slots. Each user performs both ID and EH in its assigned slot and only EH in all other slots. The optimal PS ratios are given by \eqref{eq:optimal_beta}, and the PA positions are optimized via ES.

\subsubsection{PA-assisted FDMA (FDMA-PA) \cite{Q_Yang_2025}}
The total bandwidth is equally divided into $M$ non-overlapping frequency bands, each with noise power $\sigma^2/M$. Each user employs a common PS ratio across all bands, performing ID in its assigned band and EH across all bands. The optimal PS ratios are derived in closed form for each blockage state, and PA positions are optimized via ES.

\subsubsection{PA-assisted NOMA (NOMA-PA) \cite{Q_Yang_2025}}
All PAs transmit superposed signals intended for all users over the same time-frequency resources. Assuming noncoherent power combining, each user performs EH and employs successive interference cancellation (SIC) for ID according to the post-PS SNR ordering in each blockage state. The optimal PS ratios are derived in closed form, while the power allocation shared across blockage states and PA positions are jointly optimized.

\subsubsection{Traditional TDMA (TDMA-Tra)}
A single fixed antenna at $[0,0,d]^{\mathrm T}$ serves users in equal-duration time slots. We assume that LoS connectivity between the fixed antenna and users is always available. It adopts the same frame-average total transmit power and receiver operation as TDMA-PA.

\begin{figure}[!t]
	\centering
	\subfloat[LoS blockage parameter $\phi$.]{
		\includegraphics[width=0.95\linewidth]{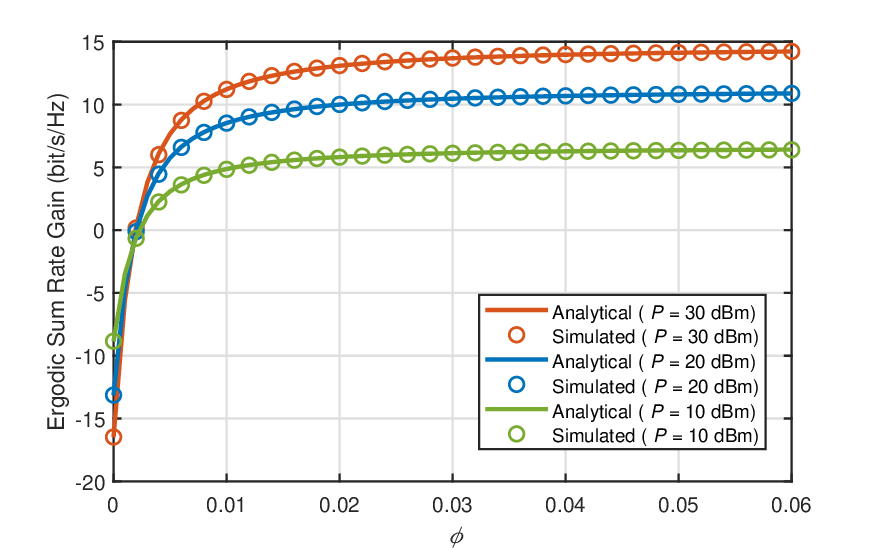}}
	\vspace{-10pt}
	\\
	\subfloat[Minimum EH requirement $Q^{\min}$.]{
		\includegraphics[width=0.95\linewidth]{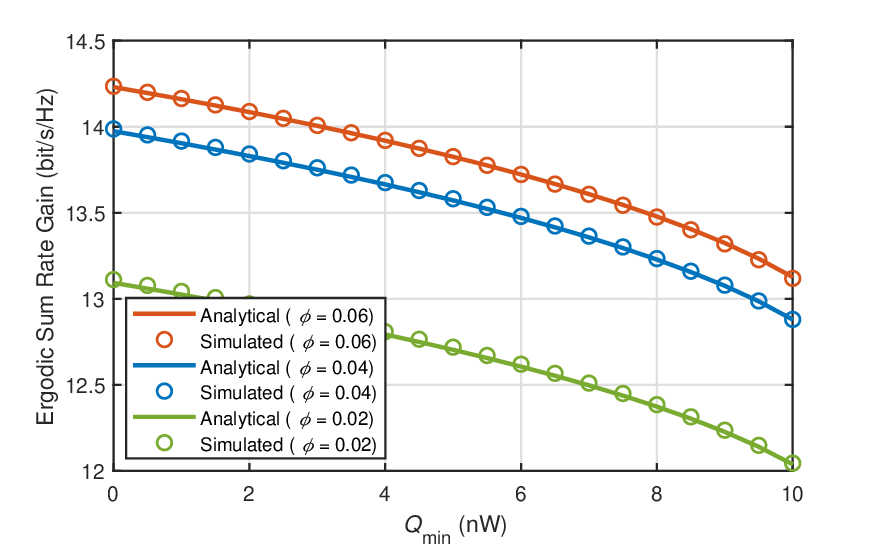}}
	\caption{Lower bound on the ergodic sum rate gain of EDMA over TDMA in the two-user case for different system parameters.}
	\label{fig:two_user_gain}
	\vspace{-15pt}
\end{figure}

\vspace{-5pt}
\subsection{Two-User Ergodic Sum Rate Gain of EDMA over TDMA}
We evaluate the lower bound on the ergodic sum rate gain of EDMA over TDMA using \eqref{eq:ergodic_LB_simplified}. The close agreement between the analytical and Monte Carlo simulation results in Fig.~\ref{fig:two_user_gain} validates our theoretical analysis, where Monte Carlo results are obtained by averaging over 10,000 independent user-location realizations with exact blockage-state probabilities. We investigate the effects of LoS blockage and minimum EH requirements to identify favorable operating regimes in which EDMA outperforms TDMA.

\subsubsection{Impact of LoS Blockage Parameter}
Fig.~\ref{fig:two_user_gain}(a) shows the lower bound on the ergodic sum rate gain of EDMA over TDMA versus the blockage parameter $\phi$ for three different transmit powers. The plotted gain increases with $\phi$. At $\phi=0.002$, it is already positive for $P=30$~dBm, approximately zero for $P=20$~dBm, and still negative for $P=10$~dBm. At $\phi=0.003$, all three curves are positive. For all three transmit powers, the gain increases rapidly at small values of $\phi$ and then gradually levels off. As $\phi$ increases, cross-region LoS links are blocked more frequently, suppressing interference during concurrent EDMA transmissions. The marginal benefit of further blockage diminishes, and each curve approaches the limit established in Corollary~\ref{cor:strong_blockage_gain}. Thus, EDMA outperforms TDMA in terms of ergodic sum rate whenever $\phi$ exceeds the threshold established in Proposition~\ref{prop:ergodic_gain_vs_phi}.

\subsubsection{Impact of Minimum EH Requirement}
Fig.~\ref{fig:two_user_gain}(b) demonstrates the lower bound on the ergodic sum rate gain of EDMA over TDMA versus the minimum EH requirement $Q^{\min}$ for three different blockage parameters. The gain decreases with $Q^{\min}$ because a more stringent EH requirement leaves less received power for ID, thereby reducing the effective SNR. When the cross-region link is blocked, this SNR reduction diminishes the spatial reuse benefit of concurrent EDMA transmissions over TDMA. This effect dominates under the considered blockage conditions, consistent with Proposition~\ref{prop:ergodic_gain_vs_Qmin}. Thus, EDMA continues to outperform TDMA throughout the tested range, although its guaranteed sum rate advantage narrows as $Q^{\min}$ increases.

\begin{figure}[t]
	\centering
	\subfloat[Sum rate versus ES grid spacing.]{
		\includegraphics[width=0.47\linewidth]{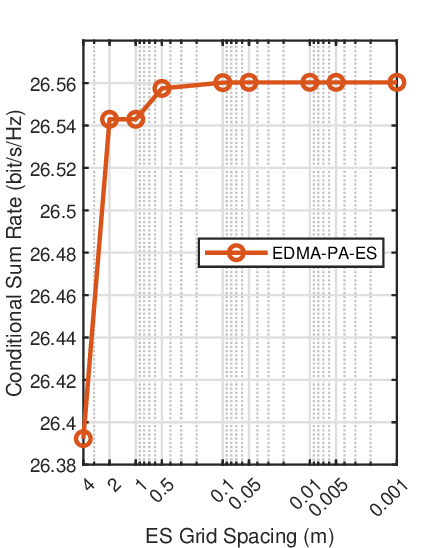}
		\label{Fig5a}}\hfill
	\subfloat[Sum rate versus SCA iteration.]{
		\includegraphics[width=0.47\linewidth]{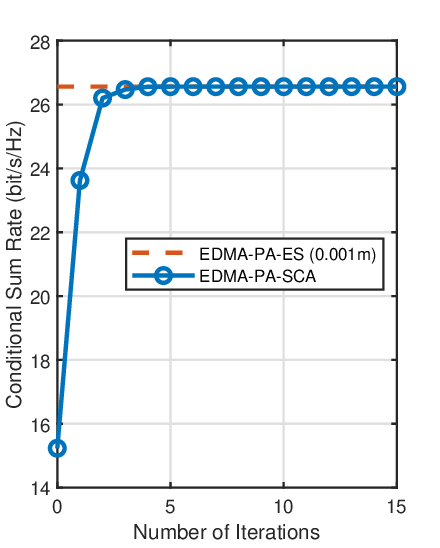}
		\label{Fig5b}}
	\caption{Convergence and near-optimality of EDMA-PA-SCA.}
	\label{Fig5}
	\vspace{-15pt}
\end{figure} 

\vspace{-5pt}
\subsection{Multi-User Sum-Rate Maximization for EDMA-Enabled SWIPT}
\subsubsection{Convergence of EDMA-PA-SCA}
Fig.~5(a) shows that the achievable sum rate gradually saturates as the ES grid spacing decreases. Specifically, reducing the grid spacing from $0.01$~m to $0.001$~m improves the sum rate by less than $10^{-7}$~bit/s/Hz. Therefore, EDMA-PA-ES with a grid spacing of $0.001$~m serves as a near-optimal benchmark. Fig.~5(b) shows the convergence of EDMA-PA-SCA. The relative sum rate gap between EDMA-PA-SCA and EDMA-PA-ES falls below $0.01\%$ within four iterations and becomes negligible after eight iterations. These results demonstrate the rapid convergence and near-optimality of EDMA-PA-SCA in the considered scenario.

\subsubsection{Impact of Transmit Power}
Fig.~6 compares the average conditional sum rates of EDMA-PA-SCA and its baselines at different transmit powers $P$. All schemes benefit from increasing $P$, with EDMA-PA-SCA consistently achieving the highest sum rate. At higher transmit powers, users can allocate a greater proportion of their received power to ID while satisfying their EH requirements. Both EDMA-based schemes outperform the other schemes because cross-region blockage suppresses interference and allows multiple users to share the same time-frequency resources. EDMA-PA-SCA outperforms EDMA-PA-FP by optimizing PA positions to effectively balance interference suppression against the loss of harvestable power caused by cross-region blockage. Thus, EDMA outperforms TDMA, FDMA, and NOMA, and optimizing the PA positions further increases its gains over these baselines.

\begin{figure}[!t]
	\centering
	\includegraphics[width=0.5\textwidth]{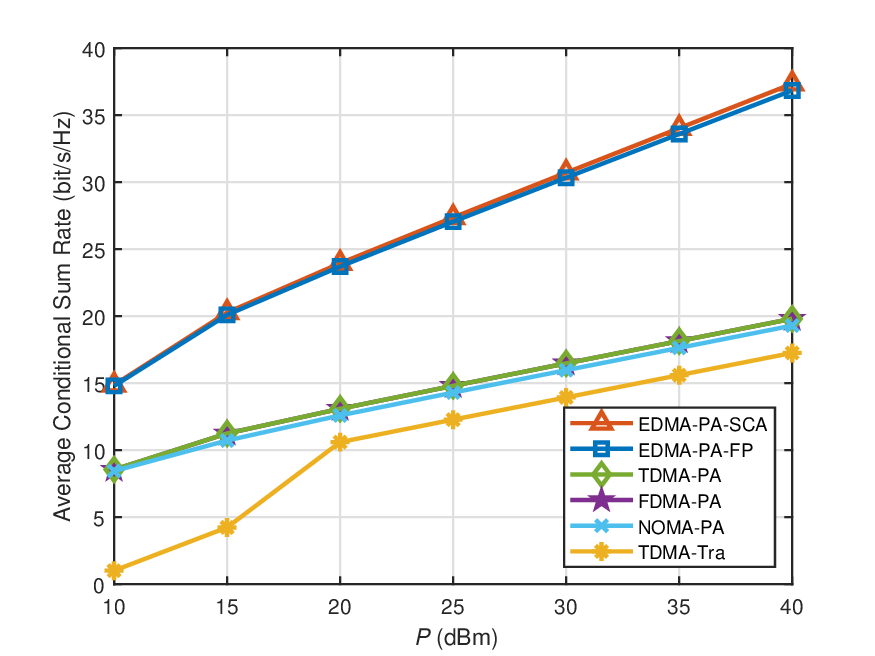}
	\caption{Average conditional sum rate versus transmit power.}
	\label{Fig6}
	\vspace{-15pt}
\end{figure}

\subsubsection{Impact of LoS Blockage Parameter}
Fig.~7 illustrates how the blockage parameter $\phi$ affects the average conditional sum rate. As $\phi$ increases, the EDMA-PA-SCA and EDMA-PA-FP curves rise rapidly at first and then gradually level off, while the other curves remain nearly constant. A larger $\phi$ makes cross-region LoS links more likely to be blocked, allowing EDMA users to receive concurrent transmissions with less interference. This explains why EDMA initially underperforms baselines but achieves a higher sum rate as blockage becomes more pronounced. Once these links are highly likely to be blocked, further increases in $\phi$ only provide little additional gain. Thus, when environmental blockage provides isolation between users, EDMA can exploit it to achieve a higher sum rate.

\begin{figure}[!t]
	\centering
	\includegraphics[width=0.5\textwidth]{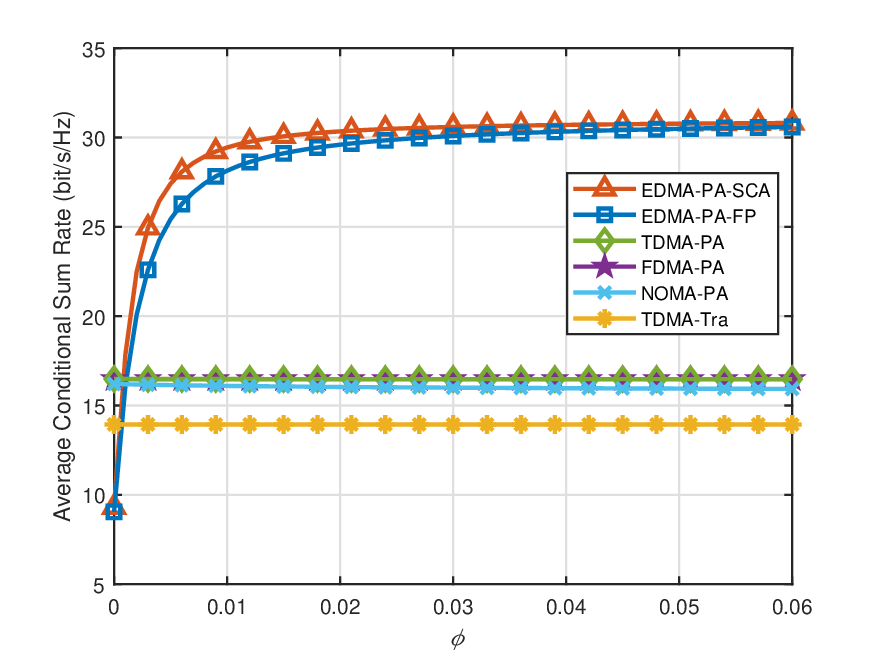}
	\caption{Average conditional sum rate versus LoS blockage parameter.}
	\label{Fig7}
	\vspace{-15pt}
\end{figure}

\begin{figure}[!t]
	\centering
	\includegraphics[width=0.5\textwidth]{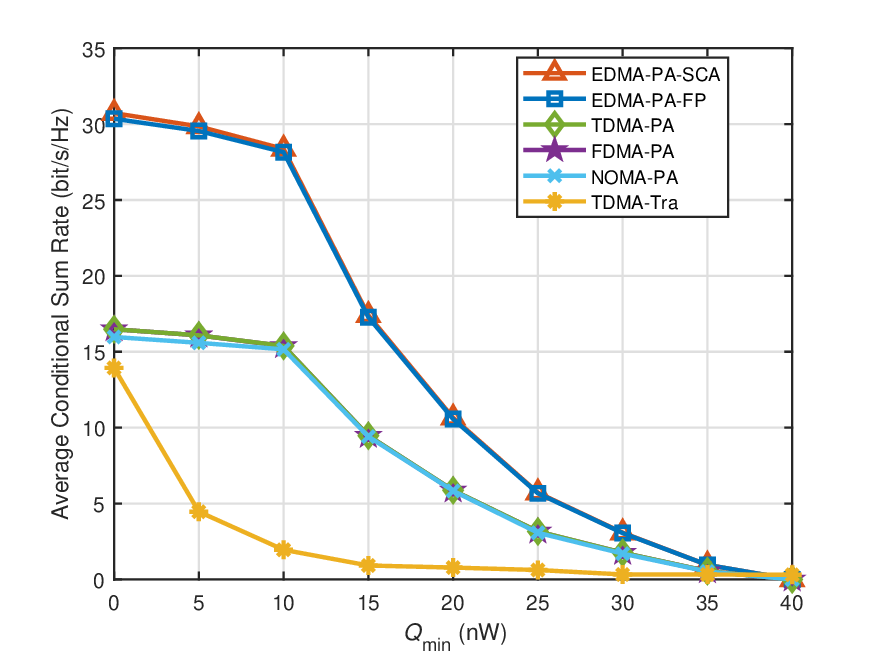}
	\caption{Average conditional sum rate versus minimum EH requirement.}
	\label{Fig8}
	\vspace{-15pt}
\end{figure}

\subsubsection{Impact of Minimum EH Requirement}
Fig.~8 shows the average conditional sum rate versus the minimum EH requirement $Q^{\min}$. As $Q^{\min}$ increases, the sum rate decreases, illustrating the tradeoff between information rate and harvested power. In particular, the sum rate of TDMA-Tra decreases sharply because users far from the fixed antenna experience severe path loss. Consequently, even a small increase in $Q^{\min}$ can render a large fraction of user deployments infeasible, significantly reducing the sum rate. Each curve characterizes the corresponding scheme's rate-energy region. Over the tested range of $Q^{\min}$, both EDMA curves lie above the baseline curves, indicating a larger rate-energy region.

\begin{figure}[!t]
	\centering
	\includegraphics[width=0.5\textwidth]{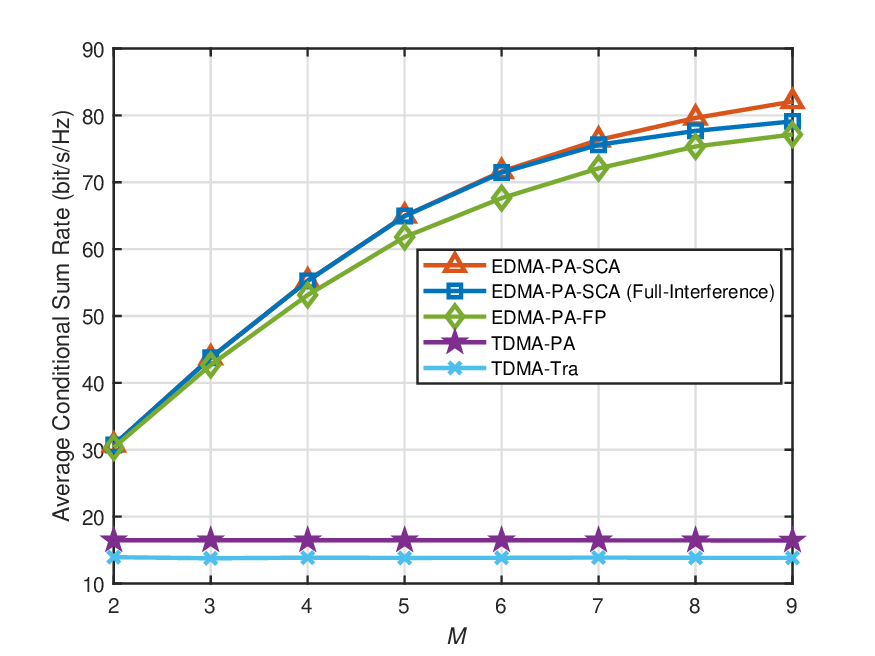}
	\caption{Average conditional sum rate versus number of users.}
	\label{Fig9}
	\vspace{-15pt}
\end{figure}

\subsubsection{Impact of Number of Users}
Fig.~9 shows the average conditional sum rate versus the number of users $M$ with the total transmit power fixed at $2$~W. As $M$ increases, the EDMA sum rate increases because the multiplexing gain outweighs the loss from power sharing, whereas the TDMA sum rate remains nearly constant due to reduced per-user time allocation. The performance gap between EDMA-PA-SCA and EDMA-PA-FP generally widens as denser deployments create greater opportunities for interference suppression via PA position optimization. To evaluate the accuracy of the adjacent-interference approximation in \eqref{eq:neighbor_approximation}, we have added a Full-Interference curve in Fig.~9, which represents the average sum rate obtained by re-evaluating the PA positions obtained by EDMA-PA-SCA while accounting for all cross-region links. The relative gap remains below 1\% for $ M \leq 7 $ and increases to 3.61\% at $ M=9 $, confirming that the adjacent-interference approximation remains reasonable.

\vspace{-5pt}
\section{Conclusion}
This paper investigated EDMA-enabled multi-user SWIPT systems leveraging PAs. For the two-user case, a semi-closed-form expression was derived for the lower bound on the ergodic sum-rate gain of EDMA over TDMA and a closed-form expression was also derived for the limiting gain under strong blockage, and the dependence of this gain on system parameters was characterized. For the general multi-user case, a sum-rate maximization problem was formulated by jointly optimizing the PA positions and PS ratios, and an SCA-based algorithm was proposed. Under cross-region blockage, EDMA outperforms TDMA, FDMA, and NOMA in terms of achievable sum rate. Since cross-region blockage suppresses inter-user interference while reducing the RF power available for EH, the impact of the EH requirement on the sum rate gain of EDMA over TDMA depends on the blockage environment.

\appendices
\section{Proof of Proposition~\ref{prop:ergodic_gain_vs_phi}}
\label{app:proof_phi}
\begin{proof}
	For notational convenience, define
	\begin{equation}
		\mathcal L(z,y)
		=D(y)-e^{-\phi v(z,y)}[D(y)+T(z,y)].
		\label{eq:L_zy}
	\end{equation}
	Differentiating with respect to $\phi$ yields
	\begin{equation}
		\frac{\partial\mathcal L(z,y)}{\partial\phi}
		=v(z,y)e^{-\phi v(z,y)}
		[D(y)+T(z,y)]>0.
	\end{equation}
	Consequently, from \eqref{eq:ergodic_LB_simplified}, we obtain
	\begin{align}
		\frac{\partial\overline{\Delta R}_{\mathrm{sum}}^{\rm LB}}
		{\partial\phi}
		&=2\mathbb E_{Z,Y}\Big[
		v(Z,Y)e^{-\phi v(Z,Y)}
		\nonumber\\
		&\qquad\times(D(Y)+T(Z,Y))\Big]>0.
		\label{eq:ergodic_phi_derivative}
	\end{align}
	Furthermore,
	\begin{equation}
		\left.\overline{\Delta R}_{\mathrm{sum}}^{\rm LB}
		\right|_{\phi=0}
		=-2\mathbb E_{Z,Y}[T(Z,Y)]<0,
	\end{equation}
	whereas
	\begin{equation}
		\lim_{\phi\to\infty}
		\overline{\Delta R}_{\mathrm{sum}}^{\rm LB}
		=2\mathbb E_Y[D(Y)]>0.
	\end{equation}
	By continuity and strict monotonicity, there exists a unique threshold $\phi^\star>0$ satisfying
	\begin{equation}
		\mathbb E_{Z,Y}\left[
		e^{-\phi^\star v(Z,Y)}
		(D(Y)+T(Z,Y))
		\right]
		=\mathbb E_Y[D(Y)].
		\label{eq:ergodic_phi_star}
	\end{equation}
	This establishes \eqref{eq:ergodic_phi_threshold}.
	
	Since \eqref{eq:ergodic_phi_star} involves spatial expectations, obtaining an explicit closed-form expression for $\phi^\star$ is challenging. To derive a sufficient condition for a positive ergodic sum rate gain, we use $v(z,y)\geq d^2$, \eqref{eq:D_bounds}, and \eqref{eq:T_bound} to obtain
	\begin{align}
		\mathcal L(z,y)
		&=[1-e^{-\phi v(z,y)}]D(y)
		-e^{-\phi v(z,y)}T(z,y)
		\nonumber\\
		&\geq D_{\min}
		-e^{-\phi d^2}(D_{\min}+T_{\max}).
	\end{align}
	The right-hand side is strictly positive whenever \eqref{eq:ergodic_phi_sufficient} holds, thereby guaranteeing $\overline{\Delta R}_{\mathrm{sum}}>0$. This completes the proof.
\end{proof}

\section{Proof of Corollary~\ref{cor:strong_blockage_gain}}
\label{app:proof_strong_blockage}
\begin{proof}
	Since $v(z,y)\geq d^2$, the omitted EDMA rate contribution satisfies
	\begin{equation}
		0\!\leq\!\overline{\Delta R}_{\mathrm{sum}}
		\!-\!\overline{\Delta R}_{\mathrm{sum}}^{\rm LB}
		\!\leq\!2e^{-\phi d^2}\log_2\!\left(1\!+\!\frac{P\eta}{\sigma^2d^2}\right),
	\end{equation}
	which vanishes as $\phi\to\infty$, establishing asymptotic tightness. By dominated convergence and \eqref{eq:ergodic_LB_simplified},
	\begin{equation}
		\lim_{\phi\to\infty}\!\overline{\Delta R}_{\mathrm{sum}}
		\!=\!\lim_{\phi\to\infty}\!\overline{\Delta R}_{\mathrm{sum}}^{\rm LB}
		\!=\!\frac{2}{h}\!\int_0^h\!D(y)\,\mathrm{d}y,
	\end{equation}
	where $h=D_W/2$. Define $a_k=\sigma^2-kQ^{\min}/\zeta$ and $b_k=a_kd^2+kP\eta$ for $k=0,1,2$. From \eqref{eq:A_y}, we have
	\begin{equation}
		1+kA(y)=\frac{a_ky^2+b_k}{a_0y^2+b_0}.
	\end{equation}
	Substituting into \eqref{eq:D_y} yields
	\begin{equation}
		2\ln(2)D(y)\!=\!\ln\!\frac{(a_1y^2+b_1)^2}
		{(a_2y^2+b_2)(a_0y^2+b_0)}.
		\label{eq:strong_blockage_log_terms}
	\end{equation}
	Integration by parts followed by the substitution $t=y/h$ yields
	\begin{equation}
		\frac{1}{h}\!\int_0^h\!\!\ln(a_ky^2\!+\!b_k)\,\mathrm{d}y
		\!=\!\ln(a_kh^2\!+\!b_k)\!-\!2\!+\!2F(s_k),
	\end{equation}
	where $s_k=a_kh^2/b_k$ and
	$F(s_k)=\int_0^1(1+s_kt^2)^{-1}\mathrm{d}t$.
	Strict EH feasibility ensures $b_k>0$ and $s_k>-1$.
	Combining the three logarithmic terms in
	\eqref{eq:strong_blockage_log_terms} and using
	$D(h)=D_{\min}$ yields
	\eqref{eq:strong_blockage_closed_form}, completing the proof.
\end{proof}

\vspace{-10pt}
\section{Proof of Proposition~\ref{prop:ergodic_gain_vs_Qmin}}
\label{app:proof_Qmin}
\begin{proof}
	For brevity, let $Q=Q^{\min}$ and $p(z,y)=e^{-\phi v(z,y)}$.
	The lower bound on the ergodic sum rate gain is
	\begin{equation}
		\overline{\Delta R}_{\mathrm{sum}}^{\rm LB}
		=2\mathbb E_{Z,Y}
		\left[(1-p(Z,Y))D(Y)-p(Z,Y)T(Z,Y)\right].
		\label{eq:EH_proof_gap}
	\end{equation}
	Under the strict EH feasibility condition,
	\begin{equation}
		A(y)\geq\frac{1}{\sigma^2}
		\left(\frac{P\eta}{d^2+D_W^2/4}
		-\frac{Q}{\zeta}\right)>0.
	\end{equation}
	By \eqref{eq:H_zy}, $H(z,y)\geq A(y)>0$.
	The event $Q=\zeta P\eta/v(Z,Y)$ has probability zero.
	Since the positive-part function is Lipschitz continuous,
	the difference quotients of $D(y)$ and $T(z,y)$ are
	uniformly bounded in a feasible neighborhood of $Q$.
	Dominated convergence thus permits differentiation
	under the expectation, with the right-hand derivative
	taken at $Q=0$. Almost surely, we have
	\begin{align}
		\frac{\partial A(y)}{\partial Q}
		&=-\frac{1}{\zeta\sigma^2},\\
		\frac{\partial H(z,y)}{\partial Q}
		&=-\frac{\mathbf{1}\{Q>\zeta P\eta/v(z,y)\}}
		{\zeta\sigma^2}.
	\end{align}
	Differentiating $D(y)$ yields
	
	\begin{align}
		\frac{\partial D(y)}{\partial Q}
		&=\frac{1}{\ln 2}
		\left[
		\frac{1}{1+A(y)}
		-\frac{1}{1+2A(y)}
		\right]
		\frac{\partial A(y)}{\partial Q}
		\nonumber\\
		&=-\frac{a_Q(y)}{\zeta\sigma^2\ln 2}.
		\label{eq:EH_proof_D_derivative}
	\end{align}
	Similarly, by \eqref{eq:EH_bQ},
	\begin{equation}
		\frac{\partial T(z,y)}{\partial Q}
		=-\frac{b_Q(z,y)}{\zeta\sigma^2\ln 2}.
		\label{eq:EH_proof_T_derivative}
	\end{equation}
	Since $p(z,y)$ is independent of $Q$, substituting
	\eqref{eq:EH_proof_D_derivative} and
	\eqref{eq:EH_proof_T_derivative} into the derivative
	of \eqref{eq:EH_proof_gap} yields
	\eqref{eq:ergodic_Q_derivative}.
	
	For each fixed $Q$, define
	\begin{align}
		J_Q(\phi)
		\triangleq\mathbb E_{Z,Y}\Big[
		&e^{-\phi v(Z,Y)}
		\big(a_Q(Y)+b_Q(Z,Y)\big)
		\nonumber\\
		&-a_Q(Y)\Big].
	\end{align}
	Then,
	\begin{equation}
		\frac{\partial\overline{\Delta R}_{\mathrm{sum}}^{\rm LB}}
		{\partial Q}
		=\frac{2}{\zeta\sigma^2\ln 2}J_Q(\phi).
		\label{eq:EH_proof_J}
	\end{equation}
	Since $a_Q(y)>0$, $b_Q(z,y)\geq0$, and $v(z,y)\geq d^2>0$, we have
	\begin{align}
		J_Q'(\phi)
		=-\mathbb E_{Z,Y}\Big[
		&v(Z,Y)e^{-\phi v(Z,Y)}
		\nonumber\\
		&\times\big(a_Q(Y)+b_Q(Z,Y)\big)
		\Big]<0.
		\label{eq:EH_proof_J_monotonicity}
	\end{align}
	Hence, the derivative in \eqref{eq:EH_proof_J}
	is strictly decreasing in $\phi$.
	
	At $\phi=0$, $J_Q(0)=\mathbb E_{Z,Y}[b_Q(Z,Y)]$.
	Since $v(z,y)\leq D_L^2+D_W^2/4+d^2$, we have
	$b_Q(z,y)=0$ for $Q\leq Q_0$. Consequently,
	$J_Q(0)=0$ and $J_Q(\phi)<0$ for all $\phi>0$.
	
	For $Q>Q_0$, the event $Q>\zeta P\eta/v(Z,Y)$
	has positive probability in a neighborhood of
	$Z=D_L$ and $|Y|=D_W/2$, implying $J_Q(0)>0$.
	Furthermore, by dominated convergence,
	\begin{equation}
		\lim_{\phi\to\infty}J_Q(\phi)
		=-\mathbb E_Y[a_Q(Y)]<0.
	\end{equation}
	By continuity and strict monotonicity, there exists
	a unique $\phi_{\mathrm{EH}}^\star(Q)>0$ satisfying
	$J_Q(\phi_{\mathrm{EH}}^\star(Q))=0$.
	This establishes \eqref{eq:EH_sensitivity_threshold}.
	Finally, since $Z$ and $Y$ are independent, their
	joint density is $f_Z(z)/D_W$ over the spatial support.
	Expanding $J_Q(\phi_{\mathrm{EH}}^\star(Q))=0$,
	exploiting the evenness of the integrand in $y$,
	and canceling the common factor $2/D_W$ yields
	\eqref{eq:EH_threshold_integral}.
	This completes the proof.
\end{proof}

\end{document}